\documentclass[11pt]{article}

\usepackage[utf8]{inputenc}
\usepackage[T1]{fontenc}
\usepackage{lmodern}
\usepackage[english]{babel}

\usepackage{iftex}
\ifPDFTeX
  \input{glyphtounicode}
\fi

\usepackage{amsmath,amssymb,amsthm,mathtools}

\usepackage[protrusion=true,expansion=false]{microtype}

\usepackage{booktabs}
\usepackage{array}
\usepackage{tabularx}
\usepackage{makecell}

\usepackage[most]{tcolorbox}

\usepackage{graphicx}
\usepackage{tikz}
\usepackage{tikz-cd}
\usetikzlibrary{arrows.meta,positioning,shapes.geometric,fit,backgrounds}

\usepackage[margin=1in]{geometry}

\usepackage[colorlinks=true,linkcolor=blue!55!black,citecolor=blue!55!black,urlcolor=blue!55!black]{hyperref}
\hypersetup{
  pdftitle={Forward Equations and Implied Trees},
  pdfauthor={Osvaldo Paulo Israel Cançado Assunção},
  pdfsubject={},
  pdfkeywords={local volatility; HJM; implied trees; forward induction; calibration}
}

\usepackage[numbers,sort&compress]{natbib}

\theoremstyle{plain}
\newtheorem{proposition}{Proposition}[section]
\newtheorem{theorem}[proposition]{Theorem}
\newtheorem{lemma}[proposition]{Lemma}
\theoremstyle{definition}

\theoremstyle{remark}

\newcommand{\Q}{\mathbb{Q}}

\newcommand{\E}{\mathbb{E}}
\newcommand{\R}{\mathbb{R}}

\newcommand{\LL}{\mathcal{L}}
\newcommand{\Ladj}{\mathcal{L}^{*}}
\newcommand{\FF}{\mathcal{F}}
\newcommand{\dW}{\,dW_t}
\newcommand{\dt}{\,dt}
\newcommand{\du}{\,du}
\newcommand{\ds}{\,ds}
\newcommand{\dy}{\,dy}

\newcommand{\dS}{\,dS}

\newcommand{\loc}{\mathrm{loc}}

\newtcolorbox{keybox}[1][]{
  enhanced, breakable,
  colback=blue!4, colframe=blue!55!black,
  boxrule=0.6pt, arc=2pt,
  left=6pt, right=6pt, top=4pt, bottom=4pt,
  fonttitle=\bfseries,
  #1
}

\title{Forward Equations and Implied Trees:\\
       A Unified No-Arbitrage View of Dupire and HJM}
\author{Osvaldo Paulo Israel Cançado Assunção\thanks{The views
expressed are the author's own and do not necessarily reflect those of
Bradesco Asset Management.}\\
\small Bradesco Asset Management}
\date{December 2026}

\begin{document}
\maketitle

\begin{abstract}
\noindent Every serious student of derivatives learns Dupire and HJM
in different courses, from different textbooks, in different
notation. This paper argues that the two derivations share a common
structural argument played on two different markets, and that their
discrete-time counterparts (Derman--Kani and Black--Derman--Toy)
share a common forward-induction calibration pattern applied to two
different curves. Recognising this provides a structural template
that can be adapted to other markets in which observed prices constrain a
functional model coefficient, subject to their own technical conditions. A
master table and a structural diagram assemble the four constructions
into one picture, distinguishing a rigorous convergence result, a
formal correspondence and structural analogies. As a concrete check,
we derive the Ho--Lee case in closed form and verify numerically, on
a synthetic curve and on a real Brazilian DI curve, that the
calibrated tree converges to it at an observed first-order rate; on
the DI curve a fine tree reproduces the fitted curve to well below
one basis point (reproduction of the market curve itself being
limited by the smooth interpolant upstream, not by the tree).
\end{abstract}

\section{Introduction}
\label{sec:intro}

Anyone who has worked through Dupire's local volatility equation in
an equity-derivatives course, and later encountered the
Heath--Jarrow--Morton drift condition in a fixed-income course, has
probably had a moment of recognition. The two derivations look
suspiciously alike. Not identical --- different markets, different
notation, different technical devices --- but suspiciously alike in
shape. Both start with a discounted price that must be a
$\Q$-martingale. Both differentiate in a contract variable (strike
in Dupire, maturity in HJM). Both end with a pointwise identity that
enslaves a drift to a vol. And both admit discrete-time counterparts
--- Derman--Kani's implied binomial tree on the equity side,
Black--Derman--Toy's short-rate tree on the rates side --- that are
calibrated by a common algorithm: forward induction on Arrow--Debreu
prices.

This paper argues that the resemblance is not accidental. The two
continuous derivations share a common structural argument, and
their discrete counterparts share a common forward-induction pattern.
A master table (Table~\ref{tab:master}) aligns the four constructions
step by step; a structural diagram (Figure~\ref{fig:square}) arranges
them at the corners of a square whose arrows are marked by status:
a continuous-limit relation on the equity side, a formal
correspondence between BDT and lognormal HJM on the rates side, and
structural analogies between markets. We spell out the analogy in each
direction, check the rates-side discrete-to-continuous statement
numerically against a closed-form target in the tractable Ho--Lee case
(Section~\ref{sec:holee}), and check on a real Brazilian DI curve that
the forward-induction algorithm reproduces the fitted curve to well
below one basis point.

Every ingredient has been known for decades: Jamshidian's
forward-induction calibration of BDT-type trees dates from
1991~\cite{jamshidian-1991}; Carmona's ``HJM
philosophy''~\cite{carmona-2007} articulates the cross-market analogy
across fixed income, credit and equity, and already derives an
HJM-type drift condition for equity models; Carmona and
Nadtochiy~\cite{carmona-nadtochiy-2009} develop an HJM-type framework
for local-volatility surfaces --- a rigorous setting for HJM-style
reasoning on the equity side, though not a proof of the specific
correspondence proposed here. What we
contribute is the explicit synthesis: putting all four constructions
--- including both discrete ones --- on the same page, in one
notation, with the shared spine visible and the mathematical status of
each link stated explicitly.
The practical payoff, we think, is that a quant who understands the
parallel can import reasoning across markets --- credit intensities,
commodity vol surfaces, LIBOR forwards --- without re-deriving the
machinery each time. Section~\ref{sec:limitations} sketches these
extensions.

We are explicit throughout about the scope of the analogy. The
arrows of the structural diagram have different status: the equity
side is a continuous-limit relation (a specialisation of
Nelson--Ramaswamy~\cite{nelson-ramaswamy}); the rates side is a formal
correspondence between BDT and lognormal HJM, with the convergence
statement checked numerically in the Ho--Lee case; and the two cross-market
vertical arrows are structural analogies at our level of treatment.
A rigorous version of those analogies would naturally be sought in
an infinite-dimensional HJM-type framework such as that of
Carmona and Nadtochiy~\cite{carmona-nadtochiy-2009}, which does not,
however, establish the specific correspondences drawn here. Section~\ref{sec:scope} states
this distinction in detail.

\subsection*{Who this is for}

If you have derived Dupire's equation once, worked through HJM once,
and wondered why they were not taught together, this paper is for
you. The technical prerequisites are graduate-level familiarity with
continuous-time finance: It\^o calculus, Black--Scholes, HJM in its
standard textbook form, and binomial-tree pricing. No result below is
new to the specialist; the contribution is selection, framing, and
honest positioning.

\setcounter{section}{1}
\section{Unified Setup and Notation}
\label{sec:setup}

The four constructions we compare live in two markets (equity and
rates) with both continuous- and discrete-time formulations. This
section fixes the single set of notational conventions used
throughout and states the technical lemma of stochastic calculus
invoked by the subsequent continuous-time derivations. A full
notation table is deferred to Appendix~\ref{app:notation}; only the
symbols essential to the derivations are introduced here.

\subsection{Probability space}
\label{sec:proba}

Fix a horizon $\mathcal{T} > 0$ and a filtered probability space
$(\Omega, \FF, (\FF_t), \Q)$ with $\Q$ the risk-neutral measure
associated with the bank-account num\'eraire
\begin{equation}
\label{eq:bank}
B_t = \exp\!\left(\int_0^t r_s \ds\right),
\end{equation}
$r_t$ adapted. In the equity part of the paper (Sections~\ref{sec:dupire}--\ref{sec:DK})
we take $r$ deterministic and typically constant; in the rates part
(Sections~\ref{sec:HJM}--\ref{sec:BDT}) $r$ is stochastic and
endogenous to the model. Let $W$ be a standard $\Q$-Brownian motion.
Throughout, ``price'' means $\Q$-price, ``martingale'' means
$\Q$-martingale, and ``no-arbitrage'' means the constraint that a
specific discounted price be a $\Q$-martingale.

\subsection{Market observables}
\label{sec:markets}

\emph{Equity market.} The underlying is a scalar It\^o diffusion
\begin{equation}
\label{eq:S-dyn}
dS_t = r S_t \dt + \sigma_\loc(S_t, t) S_t \dW,
\qquad S_0 > 0,
\end{equation}
with $\sigma_\loc$ the a priori unknown local volatility function.
The market datum is the European call surface
\begin{equation}
\label{eq:C-def}
C(K, T) := e^{-rT}\, \E^\Q[(S_T - K)^+],
\end{equation}
assumed known for all $(K, T) \in \R_{+} \times (0, \mathcal{T}]$
and sufficiently smooth that $\partial_T C$, $\partial_K C$,
$\partial_{KK} C$ exist.

\emph{Rates market.} The primitive object is the family of zero-coupon
bond prices
\begin{equation}
\label{eq:P-def}
P(t, T) := \E^\Q_t\!\left[\exp\!\left(-\int_t^T r_s \ds\right)\right],
\qquad 0 \le t \le T \le \mathcal{T},
\end{equation}
with associated instantaneous forward rates
\begin{equation}
\label{eq:f-def}
f(t, T) := - \partial_T \ln P(t, T),
\qquad r_t = f(t, t).
\end{equation}
The primary market datum is the initial curve $T \mapsto f(0, T)$ or
equivalently $T \mapsto P(0, T)$ --- a one-parameter object. The
two-parameter information that constrains the volatility structure
comes from interest-rate options (caplets and swaptions).

In both markets, then, the inverse problem involves a functional model
coefficient of two variables and observable market information that
constrains it. The equity case is naturally expressed through a
two-parameter option surface; the rates case separates the
one-parameter initial term structure, which enters as an initial
condition, from the two-parameter volatility specification, calibrated
against option data. This matching of functional degrees of freedom motivates a
calibration formulation of each inverse problem, but does not
establish well-posedness, and is one face of the parallel developed in
Section~\ref{sec:parallel}. Existence, uniqueness, stability, regularity, and
arbitrage-free interpolation of the market data each raise their
own technical questions, which we address at the point where they
arise.

\subsection{Discrete-time grids}
\label{sec:grids}

For the tree constructions we use a uniform grid $t_i = i \Delta t$,
$\Delta t = \mathcal{T}/N$, and a recombining binomial state grid with
nodes $(i, j)$, $i \in \{0, \ldots, N\}$, $j \in \{0, \ldots, i\}$.
The up-transition $\Q$-probability at node $(i, j)$ is $p_{i, j} \in
(0, 1)$; the one-step discount is $d_{i, j} := e^{-r_{i, j}
\Delta t}$. The \emph{Arrow--Debreu prices} $\psi_{i, j}$, defined as
time-zero prices of unit payoffs concentrated at each node, satisfy
the forward recursion
\begin{equation}
\label{eq:AD-recursion}
\psi_{i+1, j} = p_{i, j-1}\, d_{i, j-1}\, \psi_{i, j-1}
+ (1 - p_{i, j})\, d_{i, j}\, \psi_{i, j},
\qquad \psi_{0, 0} = 1,
\end{equation}
with the convention $\psi_{i, -1} = \psi_{i, i+1} = 0$.
Arrow--Debreu prices play, in the discrete setting, the role that
the risk-neutral density $q$ plays in the continuous equity market.

\subsection{The key lemma}
\label{sec:key-lemma}

Let $X$ be a real-valued $\Q$-It\^o diffusion,
$dX_t = \mu(X_t, t) \dt + \sigma(X_t, t) \dW$,
with transition density $q(y, t)$ smooth and decaying at infinity.
The infinitesimal generator and its formal adjoint are
\begin{align}
\label{eq:generator}
(\LL \varphi)(x, t) &= \mu(x, t) \partial_x \varphi + \tfrac{1}{2} \sigma^2(x, t) \partial_{xx} \varphi, \\
\label{eq:adjoint}
(\Ladj \chi)(x, t) &= - \partial_x[\mu \chi] + \tfrac{1}{2} \partial_{xx}[\sigma^2 \chi],
\end{align}
and $q$ satisfies the Kolmogorov forward equation
$\partial_t q = \Ladj q$.

\begin{lemma}[It\^o--adjoint duality]
\label{lem:key}
For $\varphi \in C^2(\R)$ of polynomial growth,
\begin{equation}
\label{eq:key-lemma}
\frac{d}{dt} \E^\Q[\varphi(X_t)]
= \int \varphi(y)\, \partial_t q(y, t) \dy
= \int \varphi(y)\, \Ladj q(y, t) \dy
= \int (\LL \varphi)(y, t)\, q(y, t) \dy
= \E^\Q[\LL \varphi(X_t, t)],
\end{equation}
the third equality obtained by integration by parts under the assumed
decay of $q$.
\end{lemma}

Sketch: differentiation under the integral sign gives the first
equality; the Kolmogorov forward equation $\partial_t q = \Ladj q$
gives the second; integration by parts, with vanishing boundary terms,
gives the third; the fourth is the definition of the expectation
against $q$. The outer identity
$\frac{d}{dt}\E^\Q[\varphi(X_t)] = \E^\Q[\LL\varphi(X_t, t)]$ also
follows directly from It\^o's formula. See
Appendix~\ref{app:lemma} for a complete argument, and \cite{karatzas-shreve}
for a proof under precise regularity.

Lemma~\ref{lem:key} underlies the Dupire derivation of
Section~\ref{sec:dupire} in its \emph{density form}: that derivation
uses the Kolmogorov forward equation for $q$ (second equality) and
integration by parts against the payoff (third equality). Since the
call payoff $(S - K)^+$ is not $C^2$, it is this density form, which
requires only the smoothness and decay of $q$ assumed in
Theorem~\ref{thm:dupire}, rather than It\^o's formula applied to the
payoff, that is used (alternatively, one applies the lemma to a
mollified payoff and passes to the limit). The HJM derivation of Section~\ref{sec:HJM}
uses instead the stochastic Fubini theorem, which serves the same
structural purpose (transferring differential action across an
integral) but is a formally distinct technical device.

\subsection{Reading guide}
\label{sec:reading-guide}

Sections~\ref{sec:dupire}--\ref{sec:BDT} execute the same
five-stage programme in four different corners of Table~\ref{tab:master}
(equity/rates $\times$ continuous/discrete). Section~\ref{sec:parallel}
assembles the four constructions into a master table and a
structural diagram. The reader interested only in the punchline may
skip directly to Table~\ref{tab:master} and Figure~\ref{fig:square};
Sections~\ref{sec:dupire}--\ref{sec:BDT} supply the technical detail.

\setcounter{section}{2}
\section{Continuous Equity: The Dupire Equation}
\label{sec:dupire}

This section derives the Dupire equation from the local-vol
SDE~\eqref{eq:S-dyn} in three moves: (i) Breeden--Litzenberger, which
recovers the risk-neutral marginal density $q$ from the call surface
$C$; (ii) Kolmogorov forward for $q$; (iii) integration by parts in
the integration variable $S$ to remove $q$ and leave a pointwise
identity in $C$ as a function of the strike $K$. The
same three-move structure will recur, in different technical
instantiation, in the HJM derivation of Section~\ref{sec:HJM}.

Every derivation of Dupire's equation is a version of these three
moves. What differs across textbook presentations is largely
cosmetic: whether one starts from the Fokker--Planck equation and
works to the call, or starts from the call and works back; whether
the integration by parts is performed first in $S$ or first in $K$.
The pattern underneath is the same, and once one has done the
calculation once, subsequent encounters are recognition rather than
fresh work.

\subsection{Breeden--Litzenberger}
\label{sec:BL}

From $C(K, T) = e^{-rT} \int_K^{+\infty} (S - K)\, q(S, T)\, dS$
and two differentiations in $K$, one obtains:

\begin{proposition}[\cite{breeden-litzenberger}]
\label{prop:BL}
Under the regularity of Section~\ref{sec:markets},
\begin{equation}
\label{eq:BL2}
\partial_K C = -e^{-rT}\, \Q[S_T \ge K],
\qquad
\partial_{KK} C = e^{-rT}\, q(K, T).
\end{equation}
\end{proposition}

The second identity is model-free and says that the entire
$\Q$-marginal density of $S_T$ is observable from the call surface.

\subsection{Fokker--Planck and Dupire}
\label{sec:FP-loc}

Under the local-vol dynamics~\eqref{eq:S-dyn}, the density $q(S, T)$
of $S_T$ satisfies
\begin{equation}
\label{eq:FP-loc}
\partial_T q = - \partial_S[r S q]
+ \tfrac{1}{2} \partial_{SS}[\sigma_\loc^2(S, T) S^2 q].
\end{equation}
Note that~\eqref{eq:FP-loc} concerns $\Q$-marginals only; joint
distributions do not enter. This is why Dupire's equation does not
uniquely identify a dynamical model: by Gy\"ongy's mimicking
theorem~\cite{gyongy-1986}, any It\^o process with the same
one-dimensional marginals as~\eqref{eq:S-dyn} produces the same
call surface. The local-vol coefficient recovered by Dupire is the
marginal projection of the true (unknown) dynamics onto the class
of one-factor diffusions, not the true dynamics itself.

Differentiating~\eqref{eq:C-def} in $T$, substituting~\eqref{eq:FP-loc},
and integrating by parts twice in $S$ (details in
Appendix~\ref{app:dupire-ibp}) yields Dupire's equation.

\begin{theorem}[Dupire, \cite{dupire-1994}]
\label{thm:dupire}
Assume: (i) the local-vol dynamics~\eqref{eq:S-dyn} with
$\sigma_\loc(\cdot, \cdot)$ continuous, bounded, and strictly
positive on compact subsets of $\R_+ \times \R_+$; (ii) $r$
deterministic (the constant-rate case; the extension to
deterministic $r(t)$ is analogous); (iii) the marginal density
$q(K, T)$ of $S_T$ under $\Q$ exists and is $C^{2,1}$ with
sufficient decay in $K$ that the boundary terms of the integrations
by parts of Appendix~\ref{app:dupire-ibp} vanish; (iv) $C(K, T)$
is $C^{2,1}$ with $\partial_{KK} C > 0$ on the interior of the
strike domain (a no-butterfly-arbitrage condition). Under these
assumptions, the call surface satisfies the forward PDE
\begin{equation}
\label{eq:dupire-PDE}
\boxed{\;
\partial_T C + r K \partial_K C
= \tfrac{1}{2} \sigma_\loc^2(K, T) K^2 \partial_{KK} C
\;}
\end{equation}
on $\R_{+} \times (0, \mathcal{T}]$, with initial condition
$C(K, 0) = (S_0 - K)^+$. Equivalently,
\begin{equation}
\label{eq:dupire-inversion}
\boxed{\;
\sigma_\loc^2(K, T)
= \frac{\partial_T C + r K \partial_K C}{\tfrac{1}{2} K^2 \partial_{KK} C}
\;}
\end{equation}
at every $(K, T)$ where $\partial_{KK} C > 0$.
\end{theorem}

Real market surfaces routinely violate $\partial_{KK} C > 0$ in
regions of thin liquidity, producing the well-known ``negative local
variance'' artefact; techniques for arbitrage-free interpolation of
$C$ prior to inversion~\cite{gatheral-book, kahale} address this in
practice.

\subsection{Where no-arbitrage entered}
\label{sec:dupire-noarb}

The no-arbitrage input in the derivation is a single sentence: the
drift of $S$ in~\eqref{eq:S-dyn} is $r S$ and not something else.
This is the definition of $\Q$ being risk-neutral; it is what makes
$q$ the risk-neutral marginal that Breeden--Litzenberger recovers
from $C$, and it is what fixes the drift coefficient in the
Fokker--Planck~\eqref{eq:FP-loc}.

\begin{keybox}[title={Where no-arbitrage entered (Dupire)}]
The derivation uses no-arbitrage exactly once: to fix the drift of
$S$ under $\Q$ to $r S$. Breeden--Litzenberger, Fokker--Planck, and
integration by parts are calculus on the density $q$ produced by
that identification. Concretely, the derivation uses the density
form of Lemma~\ref{lem:key}: it differentiates the call price in $T$,
substitutes the Kolmogorov forward equation~\eqref{eq:FP-loc} for $q$,
integrates by parts twice in $S$ (Appendix~\ref{app:dupire-ibp}), and
eliminates $q$ and its tail integrals using~\eqref{eq:BL2}.
\end{keybox}

The same isolation of the no-arbitrage input will occur, in a
technically different but structurally analogous form, in the HJM
derivation of Section~\ref{sec:HJM}: martingality of the discounted
bond, in place of the risk-neutral drift of the spot. The parallel
between the two is developed in Section~\ref{sec:parallel}.

Finally, Dupire's~\eqref{eq:dupire-PDE} is a \emph{forward} PDE in
$T$, contrasting with the standard Black--Scholes-type backward PDE
in $t$. Both are consequences of Lemma~\ref{lem:key}; they differ in
which side of the adjoint keeps the differential operator. A
structurally analogous forward/backward distinction organises the
rates market, with HJM being a forward theory in $T$ and its
short-rate specialisations backward theories in $t$.

\setcounter{section}{3}
\section{Discrete Equity: The Derman--Kani Implied Tree}
\label{sec:DK}

The Derman--Kani implied tree~\cite{derman-kani-1994} is the
discrete-time analogue of Dupire's construction: same inverse
problem, calibrated by forward induction on Arrow--Debreu prices
rather than by inversion of a PDE. Its algorithmic pattern
--- solve one equation per node so that a market-observed price is
reproduced --- will reappear \emph{unchanged in structure} in the
BDT calibration of Section~\ref{sec:BDT}.

\subsection{The tree and local no-arbitrage}
\label{sec:DK-tree}

We work on the grid and node system of Section~\ref{sec:grids}, with
$S_{i, j}$ the spot value at node $(i, j)$. Recombination requires
$S_{i+1, j+1} = $ up-move from $(i, j) = $ down-move from $(i, j+1)$.
The local no-arbitrage constraint is
\begin{equation}
\label{eq:DK-noarb}
\boxed{\;
p_{i, j}\, S_{i+1, j+1} + (1 - p_{i, j})\, S_{i+1, j}
= e^{r \Delta t}\, S_{i, j}
=: F_{i, j}
\;}
\end{equation}
i.e., the one-step $\Q$-expected value of $S$ equals the risk-free
forward. Given $S_{i, j}$ and the two children, \eqref{eq:DK-noarb}
determines $p_{i, j}$ uniquely as
$p_{i, j} = (F_{i, j} - S_{i+1, j}) / (S_{i+1, j+1} - S_{i+1, j})$,
provided $S_{i+1, j} < F_{i, j} < S_{i+1, j+1}$ (i.e., no static
arbitrage at $(i, j)$). Equation~\eqref{eq:DK-noarb} is the discrete
statement that under $\Q$ the spot has drift $r S$; it is the
discrete counterpart of the no-arbitrage input of Dupire.

\subsection{Forward-induction calibration}
\label{sec:DK-calibration}

Assume market call prices $C^{\text{mkt}}(K, t_{i+1})$ are given for
each grid maturity and a ladder of strikes. The tree price of a call
struck at $K$ with maturity $t_{i+1}$ is
\begin{equation}
\label{eq:DK-call-tree}
C^{\text{tree}}(K, t_{i+1})
= \sum_{j=0}^{i+1} \psi_{i+1, j}\, (S_{i+1, j} - K)^+.
\end{equation}
Derman and Kani choose the strike ladder to coincide with the tree
node ladder ($K = S_{i, j}$ at slice $i+1$), giving one equation per
new node. Combined with the recombination constraint and the local
no-arbitrage relation, this yields two equations in two unknowns
$(S_{i+1, j+1}, p_{i, j})$ per node, solved sequentially outward
from the ATM node.

\begin{proposition}[Slice-by-slice construction; \cite{derman-kani-1994}]
\label{prop:DK}
Given (i) $S_0 > 0$, (ii) deterministic $r$, (iii) a smooth
arbitrage-free call surface $C^{\text{mkt}}(K, T)$, (iv) a time
grid, and (v) a centring convention fixing one node per slice, the
Derman--Kani slice-by-slice
construction \eqref{eq:AD-recursion}, \eqref{eq:DK-noarb} produces
$(S_{i+1, j}, p_{i, j})$ sequentially from slice $i$ to slice
$i+1$. At each slice, one has $i+2$ new geometry values, of which
$i+1$ are determined by matching market calls at strikes
$K = S_{i, j}$ for $j = 0, \ldots, i$ and $1$ is determined by
the centring convention (v); the transition probabilities
follow from the no-arbitrage
constraint~\eqref{eq:DK-noarb}. When the market surface is smooth
and locally admissible in the sense of Derman--Kani (interior
consistency of forward/strike conditions at every node), the
construction proceeds through all slices and yields a recombining
tree that reproduces market calls at every grid node. The wings can
fail this admissibility --- see below --- and practical
implementations apply overrides.
\end{proposition}

The dimensional count of the construction is that the unknowns
added at slice $i+1$ (the geometry $S_{i+1, \cdot}$) equal the
market inputs plus one centring choice --- one scalar equation per
unknown, solved sequentially. In the
wings, $S_{i+1, j} < F_{i, j} < S_{i+1, j+1}$ can fail, and
practitioners apply overrides (truncation or Barle--Cakici~\cite{barle-cakici}
regularisation); these are pragmatic patches, not modifications of
the underlying inverse problem. A precise existence--uniqueness
theorem under sharp admissibility hypotheses is beyond the scope of
this paper; the practical literature on tree
implementation~\cite{barle-cakici, derman-kani-chriss} treats these questions
in detail.

As $\Delta t \to 0$, the calibrated tree converges to the local-vol
SDE~\eqref{eq:S-dyn} via the Nelson--Ramaswamy
prescription~\cite{nelson-ramaswamy}, and the tree call prices
converge to the solutions of Dupire's equation~\eqref{eq:dupire-PDE}.
The convergence is one of the horizontal arrows of the structural
diagram in Section~\ref{sec:parallel}.

\begin{keybox}[title={Where no-arbitrage entered (Derman--Kani)}]
The no-arbitrage input is the local forward
condition~\eqref{eq:DK-noarb}, $F_{i, j} = e^{r \Delta t} S_{i, j}$,
imposed at every node. This is the discrete statement that under
$\Q$ the spot has drift $r S$. Everything else --- Arrow--Debreu
recursion, calibration to market calls --- is algebra on top of that
single constraint.
\end{keybox}

The same algorithmic pattern ``build slice $i + 1$ by forward
induction on Arrow--Debreu prices to reproduce a maturity-$t_{i+1}$
market datum'' will be seen, in Section~\ref{sec:BDT}, to be
exactly how BDT is calibrated to the initial bond curve.

\setcounter{section}{4}
\section{Continuous Rates: The HJM Drift Condition}
\label{sec:HJM}

This section is the rates-market analogue of Section~\ref{sec:dupire}.
Both derivations share a common \emph{logical spine} --- (i) express
the price as a functional of postulated dynamics; (ii) impose
martingality of the discounted price; (iii) differentiate in a
contract variable --- but use different technical devices: stochastic
Fubini and It\^o on the log-bond, rather than Breeden--Litzenberger
and IBP against a density. The contract variable is now $T$ (bond
maturity) rather than $K$ (strike).

HJM has a reputation for being harder than Dupire. In the standard
textbook presentation it certainly looks harder: more indices, an
infinite family of dynamics $\{df(t, T)\}_T$ rather than a single
scalar SDE, and the stochastic Fubini theorem appearing at a
delicate moment. Once one sees the derivation as the same argument
as Dupire --- with the bond maturity $T$ playing the role of the
strike $K$, and stochastic Fubini playing the role of integration by
parts --- most of the difficulty evaporates. What remains is
bookkeeping.

\subsection{Forward-rate dynamics}
\label{sec:HJM-dyn}

Postulate for each forward rate the dynamics
\begin{equation}
\label{eq:HJM-dyn}
df(t, T) = \alpha(t, T) \dt + \sigma(t, T) \dW,
\qquad f(0, T) \text{ given},
\end{equation}
with $\alpha, \sigma$ adapted and sufficiently regular. We shall use
the integrated coefficients
\begin{equation}
\label{eq:integrated}
A(t, T) := \int_t^T \alpha(t, u) \du,
\qquad
\Sigma(t, T) := \int_t^T \sigma(t, u) \du,
\end{equation}
both integrals in maturity $u$ at fixed calendar time $t$.

\subsection{From forwards to bond dynamics}
\label{sec:HJM-P-dyn}

Setting $Y(t, T) := \ln P(t, T) = -\int_t^T f(t, u) \du$ and
applying the stochastic Fubini theorem to swap the $du$-integral
with the $\dt$ and $\dW$ increments,
\begin{equation}
\label{eq:dY}
dY(t, T)
= f(t, t) \dt - \int_t^T df(t, u) \du
= [r_t - A(t, T)] \dt - \Sigma(t, T) \dW.
\end{equation}
By It\^o applied to $P = e^Y$,
\begin{equation}
\label{eq:dP}
\frac{dP(t, T)}{P(t, T)}
= \bigl[r_t - A(t, T) + \tfrac{1}{2} \Sigma(t, T)^2\bigr] \dt
- \Sigma(t, T) \dW.
\end{equation}

The stochastic Fubini exchange plays here the role of the integration
by parts in Dupire: both transfer differential action across an
integral to convert a global identity into a pointwise one, though
the two devices are formally distinct theorems.

\subsection{Martingality and the pointwise drift condition}
\label{sec:HJM-noarb}

The no-arbitrage input is a single sentence: $\widetilde P(t, T) :=
P(t, T)/B_t$ is a $\Q$-martingale for every $T$. This is the
rates-market analogue of the drift-$=$-$rS$ statement in Dupire.
By It\^o's product rule and~\eqref{eq:dP},
\begin{equation}
\label{eq:dPtilde}
\frac{d \widetilde P(t, T)}{\widetilde P(t, T)}
= \bigl[- A(t, T) + \tfrac{1}{2} \Sigma(t, T)^2\bigr] \dt
- \Sigma(t, T) \dW,
\end{equation}
whose drift vanishes if and only if
\begin{equation}
\label{eq:A-Sigma}
\boxed{\; A(t, T) = \tfrac{1}{2} \Sigma(t, T)^2
\quad \forall\, 0 \le t \le T \le \mathcal{T}. \;}
\end{equation}
This is the integrated form of the HJM drift condition. Differentiating
in $T$ (the contract variable, playing the role of $K$ in Dupire),
$\partial_T A = \alpha(t, T)$ and $\partial_T (\tfrac{1}{2} \Sigma^2) =
\Sigma \sigma$, giving the pointwise form:

\begin{theorem}[Heath--Jarrow--Morton, \cite{HJM-1992}]
\label{thm:HJM}
Assume: (i) HJM dynamics~\eqref{eq:HJM-dyn} with $\alpha(\cdot, T)$
and $\sigma(\cdot, T)$ progressively measurable and satisfying
standard integrability conditions
($\int_0^T |\alpha(t, T)|\, dt < \infty$ and
$\int_0^T \sigma(t, T)^2\, dt < \infty$ a.s.\ for every $T$); (ii)
the bank account $B_t = \exp(\int_0^t r_s\, ds)$ with
$r_s = f(s, s)$ serves as num\'eraire; (iii) the one-factor case
(the extension to a $d$-factor Brownian is analogous, with
$\alpha = \sum_k \sigma^{(k)} \Sigma^{(k)}$); (iv) sufficient regularity of
$\sigma(t, T)$ in $T$ for the stochastic Fubini theorem to apply
(bounded $\partial_T \sigma$ suffices); (v) $\Sigma(\cdot, T)$ bounded on
$[0, T]$ for every $T$, a sufficient condition (via Novikov's
criterion) for the stochastic exponential in~\eqref{eq:dPtilde} to be
a true martingale rather than merely a local one. Under these
assumptions, $\widetilde P(t, T) = P(t, T)/B_t$ is a true
$\Q$-martingale for every
$T \in (0, \mathcal{T}]$ if and only if
\begin{equation}
\label{eq:HJM-drift}
\boxed{\;
\alpha(t, T) = \sigma(t, T)\, \Sigma(t, T)
= \sigma(t, T) \int_t^T \sigma(t, u) \du.
\;}
\end{equation}
Equivalently, the drift $\alpha$ is enslaved by $\sigma$: once $\sigma$
is chosen, $\alpha$ is determined pointwise by~\eqref{eq:HJM-drift},
with the initial curve $f(0, T)$ as boundary condition. Without (v),
the drift condition~\eqref{eq:HJM-drift} characterises only the
local-martingale property of $\widetilde P(\cdot, T)$.
\end{theorem}

\subsection{The parallel with Dupire}
\label{sec:HJM-parallel}

Table~\ref{tab:dupire-HJM} aligns the two continuous derivations. The
full four-way parallel (adding the discrete columns) is
Table~\ref{tab:master} of Section~\ref{sec:parallel}.

\begin{table}[htbp]
\centering
\caption{Dupire and HJM aligned step by step. Here
$C_t(K, T) := \E^\Q_t[e^{-r(T-t)}(S_T - K)^+]$ denotes the time-$t$
call price, so that $C_0 = C$ of~\eqref{eq:C-def}.}
\label{tab:dupire-HJM}
\small
\renewcommand{\arraystretch}{1.3}
\begin{tabular}{@{}l|l|l@{}}
\toprule
\textbf{Step} & \textbf{Dupire} & \textbf{HJM} \\
\midrule
Martingale object
  & $e^{-rt}\, C_t(K, T)$
  & $P(t, T)/B_t$ \\
Postulated dynamics
  & $dS = r S\dt + \sigma_\loc S\dW$
  & $df = \alpha \dt + \sigma \dW$ \\
Contract variable
  & strike $K$
  & maturity $T$ \\
Technical device
  & IBP twice in $S$
  & stochastic Fubini + $\partial_T$ \\
No-arbitrage input
  & drift $= rS$
  & drift of $P/B = 0$ \\
Integrated identity
  & Dupire PDE
  & $A = \tfrac{1}{2}\Sigma^2$ \\
Pointwise result
  & $\sigma_\loc^2$ inverted from $C$
  & $\alpha = \sigma \Sigma$ \\
\bottomrule
\end{tabular}
\end{table}

\begin{keybox}[title={Where no-arbitrage entered (HJM)}]
The no-arbitrage input is martingality of $\widetilde P(t, T) =
P(t, T)/B_t$ under $\Q$ for every $T$, which zeroes the drift
of~\eqref{eq:dPtilde}. Everything else --- the integrated
constraint $A = \tfrac{1}{2}\Sigma^2$ and its differentiation in $T$
--- is calculus on top of this single input.
\end{keybox}

HJM is a forward theory in $T$; short-rate specialisations (Vasicek,
CIR, Hull--White~\cite{hull-white-1993}, BDT of
Section~\ref{sec:BDT}) are backward theories in $t$. The task
remaining, to complete the four-way parallel, is to relate BDT to a
specific lognormal HJM specification --- by a formal correspondence,
not a discretisation (Section~\ref{sec:BDT}) --- and to show that its
forward-induction calibration is the discrete analogue
of~\eqref{eq:HJM-drift}. This is Section~\ref{sec:BDT}.

\setcounter{section}{5}
\section{Discrete Rates: The BDT Tree and Its Relation to HJM}
\label{sec:BDT}

The Black--Derman--Toy tree~\cite{BDT-1990} is the discrete-time
analogue of HJM: an analogous inverse problem, calibrated by forward
induction on Arrow--Debreu prices to reproduce an initial bond
curve. Our aim is to separate two statements that are often
conflated. First, the BDT tree is an Euler-type discretisation of its
\emph{own} Markov short-rate SDE and converges to it as
$\Delta t \to 0$: this is the BDT diffusion limit. Second, BDT is
related to a lognormal HJM specification only by a \emph{formal
correspondence} --- shared volatility specification, shared initial
curve, identical time-zero bond prices at grid maturities --- and not by a
discretisation: the lognormal HJM short rate is not Markov, so there
is no continuous HJM short-rate dynamics for the tree to discretise
(\S\ref{sec:BDT-HJM-map}). What the two do share exactly is the role
of calibration: forward induction on Arrow--Debreu prices is the
discrete analogue of the HJM drift condition~\eqref{eq:HJM-drift}. This completes the bottom
(rates-side) arrow of Figure~\ref{fig:square}.

\subsection{The tree}
\label{sec:BDT-tree}

At each node $(i, j)$ of the recombining grid, BDT assigns
\begin{equation}
\label{eq:BDT-r}
r_{i, j} = U_i \exp\bigl(\sigma_i \sqrt{\Delta t}\,(2j - i)\bigr),
\end{equation}
with $\{U_i\}, \{\sigma_i\}$ deterministic sequences indexed by
time slice only, and $p_{i, j} = 1/2$ throughout. Two structural
consequences: (a) $\ln r_{i, j}$ takes $i + 1$ equally-spaced
values at time slice $i$, giving lognormal $r$; (b) in this specific
parametrisation, recombination is obtained by taking $\sigma_i$ to
depend on the time slice but not on the node, since state-dependent
vol under~\eqref{eq:BDT-r} would make up-down and down-up paths land
at different values. Point (b) is a sufficient condition for
recombination in this parametrisation, not a necessary requirement
in general: other tree constructions accommodate state-dependent vol
while remaining recombining. What matters here is that BDT's choice
--- $\sigma_i$ indexed by time slice only --- is what makes BDT
correspond to a particular HJM specification below, and is the source
of the well-known endogenous linear feedback term in $\ln r$ (below).

A step of~\eqref{eq:BDT-r} can be read as an Euler discretisation of
BDT's own Markov short-rate SDE
\begin{equation}
\label{eq:BDT-SDE}
d \ln r_t = \bigl[\theta(t) + \phi(t) \ln r_t\bigr] \dt
+ \sigma(t) \dW,
\qquad \phi(t) = \sigma'(t)/\sigma(t),
\end{equation}
with $\theta, \phi, \sigma$ deterministic. The $\phi(t) \ln r_t$
term --- absent from the naive lognormal specification --- is BDT's
endogenous linear feedback in $\ln r$, an artefact of allowing
$\sigma$ to depend on calendar time under the recombination
constraint. It is mean-reverting only when
$\phi = \sigma'/\sigma < 0$, i.e.\ when the short-rate volatility
decreases in calendar time; for increasing $\sigma(t)$ it pushes
$\ln r$ away from its trend, and for constant $\sigma$ it vanishes. This
state-independence of the volatility ($\sigma_i$ depending on the time
slice but not on the node) is a \emph{sufficient} choice for recombination, not
necessary: Hull--White's exponentially decaying forward-rate vol
$\sigma(t,T) = \sigma(t) e^{-a(T-t)}$ is likewise Markovian and
recombines, with mean reversion controlled by $a$ rather than by
the feedback artefact $\phi = \sigma'/\sigma$.

\subsection{BDT as a lognormal HJM specification}
\label{sec:BDT-HJM-map}

That BDT (1990) and HJM (1992) are close relatives has been folklore
almost from the start: Jamshidian's forward induction~\cite{jamshidian-1991}
appeared in 1991, ahead of HJM's \emph{Econometrica} publication in
1992, though after HJM had been circulating as a preprint from the
late 1980s. The folklore is usually compressed into the slogan ``BDT
is HJM discretised''. The recognition tends to arrive quietly, in the
third year of teaching one or the other of these constructions, and
is rarely worked into the standard chapters of either. The slogan,
however, is too strong. The precise relation between the two is subtler than the
slogan suggests, and this subsection makes both the
correspondence and its limits explicit.

Consider HJM with proportional forward-rate vol depending only on
calendar time:
\begin{equation}
\label{eq:HJM-lognormal}
df(t, T) = \alpha(t, T) \dt + \sigma(t)\, f(t, T) \dW.
\end{equation}
The term ``lognormal HJM'' refers to the proportional vol structure
in~\eqref{eq:HJM-lognormal}. Each forward rate $f(t, T)$, for fixed
$T$, has proportional diffusion coefficient and hence a
lognormal-type specification. The short rate $r_t = f(t, t)$,
however, does \emph{not} inherit a geometric-Brownian short-rate
dynamics: as we show below, its drift involves $\partial_T f(t, t)$,
which depends on the entire forward curve. Bond prices $P(t, T)$
and the discount factor $1/B_t = \exp(-\int_0^t r_s\, ds)$ are,
by contrast, not lognormal under this specification.

The HJM drift condition~\eqref{eq:HJM-drift} adapts to
\begin{equation}
\label{eq:HJM-lognormal-drift}
\alpha(t, T) = \sigma(t) f(t, T) \int_t^T \sigma(t) f(t, u) \du.
\end{equation}
It is tempting to conclude that applying It\^o to $r_t = f(t, t)$
under~\eqref{eq:HJM-lognormal} recovers the tree-derived
SDE~\eqref{eq:BDT-SDE}, but the conclusion is not quite right, and
the way in which it fails is illuminating.

Note that $\alpha(t, t) = 0$ (the integral in~\eqref{eq:HJM-lognormal-drift}
vanishes at $T = t$). Applying It\^o's formula to
$r_t = f(t, t)$ therefore gives
\begin{equation}
\label{eq:HJM-drt}
dr_t = \partial_T f(t, T)\big|_{T=t}\dt + \sigma(t)\, r_t \dW.
\end{equation}
The drift $\partial_T f(t, t)$ depends on the entire forward curve
at time $t$, not on $r_t$ alone: HJM~\eqref{eq:HJM-lognormal} is
therefore \emph{not Markov in $r_t$}, and its true short-rate
dynamics are not of the form~\eqref{eq:BDT-SDE}. This is a general
feature of HJM: only specific vol structures (the conditions of
Cheyette~\cite{cheyette-1992} and
Ritchken--Sankarasubramanian~\cite{ritchken-sankarasubramanian})
produce a Markov short rate.

What can be said honestly is a weaker structural correspondence.
The tree~\eqref{eq:BDT-r} and HJM~\eqref{eq:HJM-lognormal} share:
(i) the same volatility specification (proportional to $f$, depending
on calendar time only); (ii) the same initial forward curve; and
(iii) the same calibrated bond prices $P(0, t_i)$ at every grid
maturity, since forward induction on the tree enforces bond
reproduction against the same initial curve HJM starts from. What
they do \emph{not} share is a common continuous-time short-rate
dynamics: HJM's short rate is non-Markovian, whereas BDT's~\eqref{eq:BDT-SDE}
is Markov by construction.

\begin{proposition}[Formal correspondence]
\label{prop:BDT-HJM}
At the level of structural inputs --- proportional forward-rate
volatility depending on calendar time only, together with an initial
forward curve --- the BDT tree~\eqref{eq:BDT-r} and the HJM
model~\eqref{eq:HJM-lognormal} agree on the time-zero bond prices
$P(0, t_i)$ at all tree grid maturities. They do not, however, coincide as continuous-time
short-rate specifications: the short rate implied by
\eqref{eq:HJM-lognormal} via It\^o is non-Markov (its drift
$\partial_T f(t, t)$ depends on the full forward curve), whereas the
tree-derived SDE~\eqref{eq:BDT-SDE} is a specific Markov
approximation. The horizontal arrow ``BDT $\leftrightarrow$ HJM lognormal'' of
Figure~\ref{fig:square} is therefore a formal correspondence at the
level of shared inputs and calibrated outputs, not a rigorous
discrete-to-continuous limit of short-rate dynamics.
\end{proposition}

Two further layers of subtlety compound this, both specific to
lognormal specifications. First, the BDT continuous
limit~\eqref{eq:BDT-SDE} is a lognormal short-rate model, and for such
models the expected bank account explodes: as first observed by Hogan
and Weintraub~\cite{hogan-weintraub} in the Eurodollar-futures context
and analysed by Sandmann and Sondermann~\cite{sandmann-sondermann},
$\E^\Q[B_t] = \E^\Q[\exp(\int_0^t r_s\, ds)] = \infty$ for every
$t > 0$, so that Eurodollar-futures-type quantities built on
continuously compounded rates are infinite. Bond prices are not
affected: for positive $r$ one has $0 < 1/B_t \le 1$, hence
$\E^\Q[1/B_t] \le 1$. Second, the lognormal HJM
specification~\eqref{eq:HJM-lognormal} is itself ill-posed: with
proportional forward-rate volatility bounded away from zero, the
drift~\eqref{eq:HJM-lognormal-drift} is superlinear in $f$ and forward
rates explode in finite time with positive probability
(Morton~\cite{morton-1988}; Heath, Jarrow and Morton~\cite{HJM-1992},
who for this reason work with a truncated, ``nearly proportional''
volatility). This defect motivated the lognormal market models of
Brace, Gatarek and Musiela~\cite{BGM-1997}.
Equation~\eqref{eq:HJM-lognormal} is therefore to be read as a formal
specification, or up to its explosion time. In the discrete tree both
defects are masked by the finiteness of the state space. The
``BDT $\leftrightarrow$ HJM lognormal'' arrow of Figure~\ref{fig:square} is
therefore formal in a stronger sense than the non-Markovianity alone
would suggest.
\label{sec:BDT-caveats}

\subsection{Calibration as the discrete HJM drift condition}
\label{sec:BDT-calibration}

Given $\{\sigma_i\}$ (exogenous, from cap volatilities) and the
initial bond curve $\{P(0, t_i)\}$, one calibrates $\{U_i\}$ by
Jamshidian's forward induction \cite{jamshidian-1991}. The
Arrow--Debreu recursion~\eqref{eq:AD-recursion} specialises to
\begin{equation}
\label{eq:BDT-AD}
\psi_{i+1, j}
= \tfrac{1}{2}\, e^{-r_{i, j-1} \Delta t}\, \psi_{i, j-1}
+ \tfrac{1}{2}\, e^{-r_{i, j} \Delta t}\, \psi_{i, j},
\end{equation}
and the calibration condition is
\begin{equation}
\label{eq:BDT-fit}
\boxed{\;
P(0, t_{i+1}) = \sum_{j=0}^{i+1} \psi_{i+1, j}
\quad \text{for } i = 0, 1, \ldots, N - 1.
\;}
\end{equation}
At step $i$, having determined $U_0, \ldots, U_{i-1}$ from prior
steps (so that $\{\psi_{k, \cdot}\}_{k \le i}$ are computable),
Equation~\eqref{eq:BDT-fit} is one scalar equation in the scalar
unknown $U_i$, entering via $r_{i, \cdot}$ in the
recursion~\eqref{eq:BDT-AD} that produces $\psi_{i+1, \cdot}$. It
is solved by Newton or bisection.

\begin{proposition}[Jamshidian, \cite{jamshidian-1991}]
\label{prop:BDT-calibration}
Given (i) an initial bond curve $\{P(0, t_i)\}_{i=1}^N$, (ii) a vol
path $\{\sigma_i\}$, and (iii) the BDT specification~\eqref{eq:BDT-r},
there exists a unique sequence $\{U_i\}_{i=0}^{N-1}$ of positive
numbers satisfying~\eqref{eq:BDT-fit} at every step, provided
$0 < P(0, t_{i+1}) < P(0, t_i)$ for every $i$ (positive discrete
forward rates; $P(0, t_0) = 1$). It is computed by forward induction,
one step per market maturity.
\end{proposition}

Existence and uniqueness follow from monotonicity:
$\sum_j \psi_{i+1, j} = \sum_j \psi_{i, j}\, e^{-r_{i, j}\Delta t}$ is
continuous and strictly decreasing in $U_i$, tends to
$\sum_j \psi_{i, j} = P(0, t_i)$ as $U_i \downarrow 0$ and to $0$ as
$U_i \to \infty$.

\medskip
\noindent\textbf{Local no-arbitrage of the calibrated tree.}
Reproducing the initial bond curve at grid maturities is a
\emph{necessary} condition for the calibrated tree to be
arbitrage-free, but not sufficient on its own. The tree is
locally arbitrage-free at every node when the transition
probabilities satisfy $p_{i,j} \in (0, 1)$ and the Arrow--Debreu
weights satisfy $\psi_{i,j} > 0$ for every $(i, j)$. Under the BDT
specification with $p_{i,j} = 1/2$ the first condition is automatic;
the second holds provided the calibrated short rates
$r_{i,j}$ are finite (so discount factors are strictly positive) and
the forward induction starts from $\psi_{0,0} = 1$. For BDT,
finiteness and positivity of the calibrated $U_i$ are guaranteed by
the condition of Proposition~\ref{prop:BDT-calibration}, namely a
strictly decreasing discount curve on the grid; continuity of
$f(0, \cdot)$ alone is not sufficient. The Ho--Lee tree of
Section~\ref{sec:holee}, which uses the same Arrow--Debreu machinery
with additive rather than multiplicative levels and requires no sign
condition, illustrates the positivity of the weights numerically: on
the BRL DI curve of Section~\ref{sec:holee-empirical} the recovered
$\psi_{i,j}$ remain positive to machine precision at every grid
resolution tested. The continuous-time limit is subject in addition
to the lognormal pathologies of \S\ref{sec:BDT-caveats}; these concern
the continuous model only and do not affect the discrete tree, whose
state space is finite.

The condition~\eqref{eq:BDT-fit} is the discrete-time analogue of
the HJM drift condition~\eqref{eq:HJM-drift} of Section~\ref{sec:HJM}.
\label{sec:BDT-discrete-HJM}
Both statements enslave a drift-like quantity (mean parameters
$\{U_i\}$ in BDT, drift coefficient $\alpha$ in HJM) to the vol
structure and the initial curve. To see the equivalence explicitly,
note that by definition of Arrow--Debreu prices,
\begin{equation}
\label{eq:AD-B}
\sum_{j = 0}^{i+1} \psi_{i+1, j}
= \E^\Q\!\left[\frac{1}{B^{\text{tree}}_{t_{i+1}}}\right],
\end{equation}
so~\eqref{eq:BDT-fit} reads
$\E^\Q[1/B^{\text{tree}}_{t_{i+1}}] = P(0, t_{i+1})$, the finite-time
analogue of the time-zero pricing identity~\eqref{eq:P-def}, i.e.\ of
the martingality of $P(\cdot, T)/B$ (\S\ref{sec:HJM-noarb}) evaluated
between $0$ and $T$.

\begin{keybox}[title={Where no-arbitrage entered (BDT)}]
The no-arbitrage input is~\eqref{eq:BDT-fit}, imposed at every $i$.
This is the discrete-time statement that the discounted bond price
is a $\Q$-martingale, and it is the finite version of the HJM drift
condition. Everything else --- the tree specification, the
Arrow--Debreu recursion, the forward-induction algorithm --- is
algebra on top.
\end{keybox}

The four-way parallel is complete. In each of Dupire (\S\ref{sec:dupire}),
Derman--Kani (\S\ref{sec:DK}), HJM (\S\ref{sec:HJM}), and BDT
(this section), we have identified the single no-arbitrage input,
the technical device that transports it into a pointwise identity,
and the calibrated coefficient that results. Section~\ref{sec:parallel}
assembles the four into the master table and the structural diagram.

\section{The Explicit Parallel}
\label{sec:parallel}

Sections~\ref{sec:dupire}--\ref{sec:BDT} presented the four
constructions and pointed, along the way, at their structural
similarity: a common logical spine implemented with market-specific
technical devices. This section makes the parallel explicit and
delimits it. We proceed in four steps. Section~\ref{sec:master}
lays out the master table that aligns the four routes step-by-step
--- the visual centre of the paper. Section~\ref{sec:bridges}
draws the discrete $\to$ continuous relations within each market and
the equity $\leftrightarrow$ rates analogies across markets
as a structural diagram. Section~\ref{sec:fphidden} addresses a
subtlety that often confuses students: where the Fokker--Planck
equation, so explicit in Dupire, actually hides in HJM.
Section~\ref{sec:scope} summarises the parallel and states the
mathematical status of each relation.

\subsection{The master table}
\label{sec:master}

Table~\ref{tab:master} is the visual centre of the paper. Each column
is one of the four constructions; each row is a step in the common
logical spine. Reading the table \emph{across} rows exposes the
analogy; reading it \emph{down} columns recovers the individual
derivations of Sections~3--6.

\begin{table}[htbp]
\centering
\caption{The four constructions aligned step-by-step. Each row is a
stage in the same no-arbitrage argument, in the order of the spine of
\S\ref{sec:scope}; the last row is the identified coefficient. $C_t(K, T)$ denotes the time-$t$ call price
(Table~\ref{tab:dupire-HJM}) and $C_{i,j}(K)$ the value at node
$(i, j)$ of the call struck at $K$.}
\label{tab:master}
\footnotesize
\renewcommand{\arraystretch}{1.35}
\setlength{\tabcolsep}{4pt}
\begin{tabularx}{\textwidth}{@{}l|XX|XX@{}}
\toprule
& \multicolumn{2}{c|}{\textbf{Equity (local volatility)}}
& \multicolumn{2}{c}{\textbf{Rates (HJM / short rate)}} \\
\cmidrule(lr){2-3}\cmidrule(l){4-5}
\textbf{Step}
& \makecell[c]{\textbf{Dupire}\\ \small(continuous)}
& \makecell[c]{\textbf{Derman--Kani}\\ \small(discrete)}
& \makecell[c]{\textbf{HJM}\\ \small(continuous)}
& \makecell[c]{\textbf{BDT}\\ \small(discrete)} \\
\midrule

\makecell[l]{Martingale\\ object under $\Q$}
& $e^{-rt}\, C_t(K,T)$
& $e^{-r t_i}\, C_{i,j}(K)$
& $P(t,T)/B_t$
& \makecell[l]{discounted tree\\ bond price} \\

\makecell[l]{Contract\\ variable}
& strike $K$, maturity $T$
& \makecell[l]{strike $S_{i,j}$,\\ maturity $t_{i+1}$}
& maturity $T$
& maturity $t_{i+1}$ \\

\makecell[l]{Observed\\ market datum}
& call surface $C(K,T)$
& call prices at nodes
& curve $P(0,T)$
& \makecell[l]{curve $\{P(0,t_i)\}$\\ + caplet vols} \\

\makecell[l]{Density /\\ propagator}
& \makecell[l]{$q(K,T)=e^{rT}\partial_{KK}C$\\ (Breeden--Litzenberger)}
& Arrow--Debreu $\psi_{i,j}$
& \makecell[l]{bond family\\ $\{P(t,T)\}_T$}
& Arrow--Debreu $\psi_{i,j}$ \\

\makecell[l]{No-arbitrage\\ constraint}
& \makecell[l]{drift $=rS$\\ (risk-neutral)}
& \makecell[l]{$F_{i,j}=e^{r\Delta t}S_{i,j}$\\ (local forward)}
& \makecell[l]{drift of $P/B$ $=0$\\ (martingality)}
& \makecell[l]{$P(0,t_{i+1})\!=\!\sum_j\psi_{i+1,j}$\\ (bond reproduction)} \\

\makecell[l]{Technical\\ manipulation}
& \makecell[l]{Fokker--Planck\\ + IBP twice in $S$}
& \makecell[l]{node-by-node\\ forward induction}
& \makecell[l]{stochastic Fubini\\ + $\partial_T$ on drift eq.}
& \makecell[l]{forward induction\\ (Jamshidian)} \\

\makecell[l]{Free coefficient\\ (calibrated)}
& $\sigma_\loc(S,t)$
& \makecell[l]{tree geometry\\ $\{S_{i,\cdot}\}$}
& $\sigma(t,T)$
& \makecell[l]{vol path\\ $\{\sigma_i\}$} \\

\makecell[l]{Enslaved\\ by (constraint)}
& \makecell[l]{drift of $S$\\ (fixed a priori)}
& \makecell[l]{transition probs\\ $\{p_{i,j}\}$}
& \makecell[l]{drift $\alpha(t,T)$\\ enslaved to $\sigma$}
& \makecell[l]{means $\{U_i\}$\\ enslaved to curve} \\

\makecell[l]{Pointwise /\\ algorithmic result}
& \makecell[l]{$\sigma^2_\loc(K,T)$ from\\ $\partial_T C,\partial_K C,\partial_{KK}C$}
& $(S_{i+1,j+1},p_{i,j})$ solved
& \makecell[l]{$\alpha=\sigma\Sigma$\\ (closed form)}
& $U_i$ solved per step \\

\bottomrule
\end{tabularx}
\end{table}

Two observations should be extracted from the table before moving on.

\medskip
\noindent\textbf{Observation 1 (common logical spine).}
Every column executes the same five-stage programme: (i) pick a
$\Q$-martingale whose value encodes an observable market price;
(ii) express it as a functional of the postulated dynamics via a
propagator (a density in Dupire, Arrow--Debreu prices in the trees,
the family of zero-coupon bond prices in HJM); (iii) impose the
no-arbitrage constraint on the drift; (iv) apply a technical device
that transports the martingality condition to a pointwise or per-node
identity; (v) read off the free coefficient. What differs across
columns is not only the concrete instantiation of each stage but
also the technical device in stage~(iv): integration by parts against
$q$ in Dupire, stochastic Fubini and It\^o's product rule in HJM,
node-by-node fitting to market prices in Derman--Kani, and forward
induction on Arrow--Debreu prices in BDT. These devices are not
literally the same theorem; they are analogous devices serving the
same structural purpose, and the sense in which the four columns
``parallel'' each other is a claim about the spine, not about the
technical steps.

\medskip
\noindent\textbf{Observation 2 (counts of degrees of freedom).}
After the no-arbitrage constraint has done its work, the free
coefficient is a function of two variables in three of the four
columns: $\sigma_\loc(K,T)$ in Dupire, the geometry $\{S_{i,j}\}$ in
Derman--Kani, and $\sigma(t,T)$ in HJM. BDT is the exception: its
volatility path $\{\sigma_i\}$ depends on calendar time only and,
together with the means $\{U_i\}$ fixed by the initial curve, can
match a one-parameter family of option data (e.g.\ a caplet
volatility term structure) but not a full caplet/swaption surface.
In the two-variable columns the market data used to calibrate the
free coefficient is likewise two-variable: the call surface $C(K,T)$
in equity, and the caplet/swaption implied-vol surface in rates. The initial forward
curve plays, in the rates column, the role that
$C(K,0)=(S_0-K)^+$ plays in equity: a boundary condition, not the
primary calibration target for $\sigma(t,T)$; HJM matches the
initial curve trivially (initial condition) and $\sigma(t,T)$ is
then calibrated against caplet/swaption data --- the LMM
specialisation of \S\ref{sec:limitations-extensions} organises this
in practice. Two-variable freedom against two-variable data motivates a
calibration formulation of each inverse problem, but does not
establish well-posedness; existence, uniqueness,
stability, and arbitrage-free interpolation each raise their own
technical questions.

\begin{keybox}[title={Where no-arbitrage entered, in one sentence}]
In all four constructions, no-arbitrage enters through a \emph{single
structural constraint} --- martingality of a discounted price under
$\Q$, or equivalently, the identification of the drift of that price
with the risk-free rate --- imposed once globally in the continuous
columns (Dupire, HJM) and locally at every node or time step in the
discrete columns (Derman--Kani, BDT). It is one form of constraint,
not one instance of its application. Every subsequent manipulation is
calculus or algebra on that single form of constraint.
\end{keybox}

\subsection{The two bridges: a structural diagram}
\label{sec:bridges}

The master table is a horizontal statement (four columns, one row per
step). It is complemented by a vertical statement: the four
constructions can be arranged at the corners of a structural diagram
whose arrows have \emph{three} different mathematical statuses, and
the diagram marks each one differently. The top horizontal arrow
(Derman--Kani $\to$ Dupire) is a continuous-limit relation of
diffusion-approximation type. The bottom horizontal arrow
(BDT $\leftrightarrow$ lognormal HJM) is a \emph{formal
correspondence}, not a convergence result, for the reasons given in
\S\ref{sec:BDT-HJM-map}. The vertical arrows are structural analogies
between the equity and rates markets, not theorems. The diagram is
not commutative in a category-theoretic sense --- it is a pedagogical
map summarising which constructions are related and by what type of
relation.

\begin{figure}[htbp]
\centering
\begin{tikzcd}[column sep=10em, row sep=5em,
  every arrow/.append style={-{Latex[length=2mm]}}]
\text{\textbf{Derman--Kani tree}}
  \arrow[r, "\scriptstyle\text{diffusion approximation}" above,
            "\scriptstyle\Delta t \to 0" below]
  \arrow[d, dashed, "\scriptstyle\text{structural analogy}" left]
& \text{\textbf{Dupire PDE}}
  \arrow[d, dashed, "\scriptstyle\text{structural analogy}" right] \\
\text{\textbf{BDT tree}}
  \arrow[r, dotted, <->, "\scriptstyle\text{formal correspondence}" above,
            "\scriptstyle\text{(Ho--Lee analogue: checked numerically, \S\ref{sec:holee})}" below]
& \text{\textbf{HJM (lognormal)}}
\end{tikzcd}
\caption{The four constructions arranged as a structural diagram, with
three kinds of arrow. \textbf{Solid arrow (top):} continuous-limit
relation of diffusion-approximation type, a specialisation of the
framework of Nelson and Ramaswamy~\cite{nelson-ramaswamy} to the
Derman--Kani parametrisation. \textbf{Dotted double arrow (bottom):}
formal correspondence between BDT and lognormal HJM at the level of
shared inputs (volatility specification, initial curve) and calibrated
time-zero bond prices at grid maturities; it is \emph{not} a discrete-to-continuous
limit of short-rate dynamics, since the lognormal HJM short rate is
non-Markov (\S\ref{sec:BDT-HJM-map}). The rates-side horizontal
convergence statement is checked in the tractable Ho--Lee (Gaussian,
additive) case of Section~\ref{sec:holee}: the continuous limit is
available in closed form, and the tree's convergence to it is checked
numerically. \textbf{Dashed arrows (vertical):}
structural analogies rather than theorems --- the ``HJM philosophy''
articulated by Carmona~\cite{carmona-2007}; Carmona and
Nadtochiy~\cite{carmona-nadtochiy-2009} and Schweizer and
Wissel~\cite{schweizer-wissel} develop rigorous HJM-type frameworks
for option prices on the equity side, which motivate but do not
establish these analogies.}
\label{fig:square}
\end{figure}
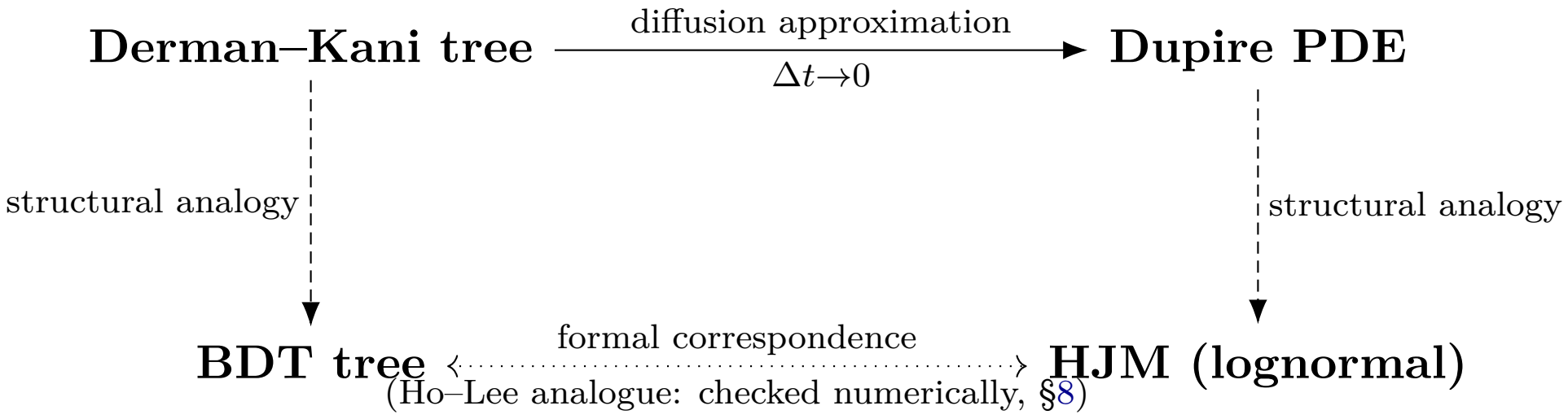

\medskip
\noindent\textbf{Horizontal bridges: discrete $\to$ continuous.}
The two horizontal arrows have different status, and it is worth
being precise about why. On the equity side, a recombining tree in a
log-transformed state variable is a Markov chain that, when its local
mean and variance are matched to those of the local-vol SDE,
converges weakly to that SDE in the $\Delta t \to 0$ limit --- a
specialisation of the diffusion-approximation framework of Nelson and
Ramaswamy~\cite{nelson-ramaswamy}, subject to that framework's
regularity conditions; the associated pricing PDE is Dupire's. On the
rates side the same mechanism applies to a tree whose target is a
\emph{Markov} short-rate SDE. The BDT tree is Markov by construction,
and its step can be read as an Euler step of the SDE~\eqref{eq:BDT-SDE};
but the lognormal HJM specification is not Markov in $r_t$
(\S\ref{sec:BDT-HJM-map}), so there is no single continuous short-rate
dynamics for the BDT tree to converge \emph{to} on the HJM side. What
BDT and lognormal HJM share is a volatility specification, an initial
forward curve, and time-zero bond prices at grid maturities --- a formal
correspondence, which the diagram marks as such. The rates-side
convergence statement is therefore checked where it can be made
precise: in the Gaussian Ho--Lee case, where the HJM short rate
\emph{is} Markov and the calibrated tree levels $\{a_i\}$ are found
numerically to converge to the closed-form short-rate
mean~\eqref{eq:holee-mean} implied by the HJM drift condition, with an
observed first-order rate in $\Delta t$ (Section~\ref{sec:holee}, on
synthetic and real curves).
The BDT/lognormal-HJM relation is retained as a formal correspondence.

\medskip
\noindent\textbf{Vertical bridges: equity $\leftrightarrow$ rates.}
The vertical arrows are structural analogies of two different sorts.
On the continuous side, the analogy is the ``HJM philosophy''
articulated by Carmona~\cite{carmona-2007}: model the market
observable (call surface / bond curve) directly, impose martingality
of the appropriate discounted price, read off a drift condition that
enslaves the drift to the vol. Carmona already carries this
programme into the equity market, deriving HJM-type consistency and
drift conditions for equity models; what we add is the four-way
alignment, including both discrete constructions, and an explicit
statement of the status of each link. Carmona and
Nadtochiy~\cite{carmona-nadtochiy-2009} develop an HJM-type framework
for local-volatility surfaces in infinite-dimensional stochastic
analysis, and Schweizer and Wissel~\cite{schweizer-wissel} construct
arbitrage-free market models for option prices across strikes; these
are natural settings in which to seek a rigorous version of the
cross-market analogy drawn here. That version is not established
in~\cite{carmona-nadtochiy-2009, schweizer-wissel} and lies beyond the
scope of this paper. On the discrete side, the analogy is sharper: both
Derman--Kani and BDT are calibrated by \emph{forward induction} on
Arrow--Debreu prices, following the same algorithmic pattern of
marching forward in time and solving, at each new time-slice, one
equation per node (per market maturity in BDT) so that a
market-observed price is reproduced. The equations solved are
formally different --- fitting a call price in Derman--Kani, fitting
a bond price in BDT --- but the algorithmic template is common.

\medskip
\noindent\textbf{Reading the diagram.} The diagram should be read
arrow by arrow, not path by path: because its arrows have different
status, composing them does not yield a theorem. What it offers is a
map --- which constructions are related, and whether by a
continuous-limit relation, a formal correspondence, or a structural
analogy. Section~\ref{sec:scope} inventories these relations and
delimits the scope of the parallel accordingly.

\medskip
\noindent\textbf{Why this diagram is not in the standard textbooks.}
The reason the parallel of Figure~\ref{fig:square} does not appear
in standard textbook treatments is not that it is controversial ---
it is not --- but that textbooks are organised by asset class.
Equity chapters go with equity chapters, rates chapters with rates
chapters, and cross-market analogies fall between the sections:
local volatility and Dupire are treated in equity
texts~\cite{gatheral-book}, HJM and short-rate trees in rates
texts~\cite{brigo-mercurio, bjork-book}, and general texts that cover
both continuous constructions (e.g.~\cite{shreve-vol2}) place them in
disjoint chapters. This is a limitation of the format, not of the
subject.

\subsection{The hidden Fokker--Planck in HJM}
\label{sec:fphidden}

A source of confusion for students trained first on Dupire is the
apparent asymmetry between the two continuous columns of
Table~\ref{tab:master}: Fokker--Planck appears explicitly in Dupire
but not in HJM. The asymmetry is only apparent. In the Musiela
parametrisation~\cite{musiela-1993} $g(t, x) := f(t, t + x)$, the forward curve
$g(t, \cdot)$ satisfies a stochastic PDE and, under sufficient
regularity, an infinite-dimensional Kolmogorov-forward equation
governs the evolution of its law. Carmona and
Nadtochiy~\cite{carmona-nadtochiy-2009} develop an HJM-type
construction of this kind for local-volatility surfaces; by analogy,
the HJM drift condition can be read as the pointwise-in-$T$ projection of the
infinite-dimensional martingality condition, in structural
analogy with Dupire being the pointwise-in-$K$ projection of the
martingality of the discounted call prices $e^{-rt}C_t(K, T)$ for
every $K$.
The Dupire case admits closed-form inversion for the free coefficient
$\sigma^2_\loc$; the HJM case does not, and one reads off the
enslaved drift $\alpha$ instead. The heuristic connection --- IBP
in $S$ (Dupire) and differentiation in $T$ (HJM) as two ways of
transporting differential action across an integral --- is
operational, not theorem-level; a rigorous unification is not established here, nor, in this
specific form, in~\cite{carmona-nadtochiy-2009}.

\subsection{Summary of the parallel, and scope of the analogy}
\label{sec:scope}

We collect the parallel in a compact form for reference in the
remainder of the paper. The five-line ``spine'' below is the
structural argument common to all four constructions; the reader can
verify that Sections~\ref{sec:dupire}--\ref{sec:BDT} each instantiate
it, with the concrete technical devices differing from column to
column as displayed in Table~\ref{tab:master}.

\begin{quote}\itshape
(i) Fix a $\Q$-martingale whose value encodes an observable market
price. (ii) Express the price as a functional of the postulated
dynamics via a propagator suited to the market (a density in Dupire,
Arrow--Debreu prices in the trees, the family of zero-coupon bond
prices in HJM). (iii) Impose that the discounted price is a
$\Q$-martingale (equivalently, that its drift takes its risk-neutral
value). (iv) Apply a technical device that transports the
martingality condition to a pointwise or per-node identity
(integration by parts against $q$; stochastic Fubini and It\^o's
product rule; node-by-node fitting to market prices; forward
induction on Arrow--Debreu prices). (v) Read off the free coefficient of the model,
whose evolution is thereby determined by the observable.
\end{quote}

\medskip
\noindent\textbf{Scope of the analogy.}
The four-way parallel developed in this section combines three kinds
of relations of \emph{different mathematical status}, and it is
useful to state explicitly which is which:

\begin{itemize}
\itemsep2pt
\item \textbf{Rigorous relations.} One relation in the diagram is
rigorous: the convergence of a recombining tree whose local mean
and variance match those of a target \emph{Markov} SDE to that SDE in
the $\Delta t \to 0$ limit, as a specialisation of the
diffusion-approximation framework of Nelson and
Ramaswamy~\cite{nelson-ramaswamy}, subject to that framework's
regularity hypotheses. In the diagram this is the top horizontal
arrow (Derman--Kani $\to$ Dupire). On the rates side, the
corresponding statement in the tractable Ho--Lee case, where the HJM
short rate is Markov, is supported by numerical evidence against a
closed-form continuous limit (Section~\ref{sec:holee}); it is not
proved here.

\item \textbf{Formal correspondences.} The BDT $\leftrightarrow$ HJM lognormal
relation, discussed in \S\ref{sec:BDT-HJM-map}, is a formal
correspondence at the level of shared structural inputs (volatility
specification, initial forward curve) and calibrated time-zero bond prices at
grid maturities. It is \emph{not} a discrete-to-continuous limit of
short-rate dynamics: HJM~\eqref{eq:HJM-lognormal} is not Markov in
$r_t$ in general, whereas the tree-derived SDE~\eqref{eq:BDT-SDE} is
Markov by construction. The correspondence is subject to the further
lognormal caveats of Section~\ref{sec:BDT-caveats} (explosion of the
expected bank account in the BDT limit; finite-time explosion of
lognormal HJM forward rates).

\item \textbf{Structural analogies.} The cross-market vertical
relations --- ``Dupire is to the equity market what HJM is to the
rates market'', and its discrete counterpart ``Derman--Kani is to
Dupire what BDT is to HJM'' --- are structural analogies rather
than theorems. They rest on a shared logical spine (steps
(i)--(v) above) and on the observation that in both markets a two-variable free
coefficient is constrained by two-parameter option data (the call
surface; the caplet/swaption surface), with the rates curve entering
as an initial condition (Observation~2 above). A rigorous version would naturally be
sought in an infinite-dimensional HJM-type framework such as that of
Carmona and Nadtochiy~\cite{carmona-nadtochiy-2009}; that work does
not establish the specific correspondences drawn here, and doing so
is beyond the scope of this paper.

\item \textbf{Pedagogical value.} The parallel is useful precisely
because it exposes structure that is real but scattered across
disconnected pieces of the literature. Recognising that an analogous
inverse problem is being solved in four different guises --- subject
to each market's own technical conditions --- equips the reader ---
student or practitioner --- to generalise the argument to other
two-parameter market data families (credit spreads, commodity vol
surfaces, LIBOR forwards) without re-deriving the machinery from
scratch, provided the specific technical conditions of the target
market are checked.
\end{itemize}

The rest of the paper --- the closed-form sanity check via Ho--Lee
(Section~\ref{sec:holee}) and the discussion of the limitations of
the analogy (Section~\ref{sec:limitations}) --- can be read as
verifications and qualifications of this spine.

\section{Ho--Lee as a Clean Sanity Check}
\label{sec:holee}

The four-way parallel developed in Sections~\ref{sec:dupire}--\ref{sec:parallel}
combines a continuous-limit relation on the equity side, a formal
correspondence between BDT and lognormal HJM on the rates side, and
structural analogies across markets. Because the BDT/lognormal-HJM
relation is only formal (\S\ref{sec:BDT-HJM-map}), the rates-side
convergence statement has to be checked where it can be made
precise: in the Gaussian Ho--Lee case, where the HJM short rate is
Markov. In this
section we exhibit, in the tractable case of Ho--Lee, that the
horizontal statement in the rates market can be checked against a
closed-form target: the continuous Ho--Lee drift, and hence the mean
of the short rate, is given in closed form by the HJM drift condition
of Section~\ref{sec:HJM} applied to a constant vol structure, and the
calibrated tree levels $\{a_i\}$ are shown numerically to converge to
that mean, with an observed first-order rate in $\Delta t$. The exercise is a sanity check on the whole
apparatus; it also serves as a proof of concept for the reader who
wishes to implement the analogous check for BDT lognormal or for
Derman--Kani on the equity side.

\subsection{HJM drift condition specialised to Ho--Lee}
\label{sec:holee-drift}

The Ho--Lee model~\cite{ho-lee-1986} is HJM with a constant vol
structure: in the notation of Section~\ref{sec:HJM-dyn},
\begin{equation}
\label{eq:holee-vol}
\sigma(t, T) \; \equiv \; \sigma \; > \; 0
\qquad \text{for all } 0 \le t \le T.
\end{equation}
Substituting into the HJM drift condition~\eqref{eq:HJM-drift} yields,
in closed form,
\begin{equation}
\label{eq:holee-hjm-drift}
\alpha(t, T)
\; = \; \sigma \int_t^T \sigma \du
\; = \; \sigma^2 (T - t).
\end{equation}
The instantaneous forward-rate dynamics become
$df(t, T) = \sigma^2 (T - t) \dt + \sigma \dW$, and the short rate
$r_t = f(t, t)$ satisfies (standard calculation, e.g.~\cite{bjork-book})
\begin{equation}
\label{eq:holee-SDE}
dr_t
\; = \; \underbrace{\bigl[\partial_T f(0, t) + \sigma^2 t\bigr]}_{=: \theta^*(t)} \dt
\,+\, \sigma \dW,
\end{equation}
in which the drift $\theta^*(t)$ is entirely determined by the
initial forward curve and the vol. Explicitly, the mean of $r_t$ is
\begin{equation}
\label{eq:holee-mean}
\E^\Q[r_t]
\; = \; f(0, 0) + \int_0^t \theta^*(s) \ds
\; = \; f(0, t) + \tfrac{1}{2} \sigma^2 t^2.
\end{equation}
This last identity is the pointwise consequence of the HJM drift
condition in the Ho--Lee case, expressed at the level of first
moments of the short rate.

\subsection{The additive tree and its calibration}
\label{sec:holee-tree}

For Ho--Lee, the tree analogue of the BDT specification of
Section~\ref{sec:BDT-tree} is \emph{additive} in the short rate rather
than multiplicative in its log: at node $(i, j)$,
\begin{equation}
\label{eq:holee-tree-r}
r_{i, j} \; = \; a_i + \sigma \sqrt{\Delta t}\, (2j - i),
\qquad i = 0, 1, \ldots, N, \quad j = 0, 1, \ldots, i,
\end{equation}
with up-transition probability $p_{i, j} = 1/2$ at every node. The
sequence $\{a_i\}_{i = 0}^{N-1}$ plays the role that
$\{U_i\}$ plays in BDT: it is the level of the short rate on slice
$i$, calibrated by forward induction to reproduce the initial bond
curve. Note that $a_i$ is additive here (whereas $U_i$ is
multiplicative in BDT), because Ho--Lee is Gaussian rather than
lognormal.

The Arrow--Debreu recursion~\eqref{eq:BDT-AD} specialises to
\begin{equation}
\label{eq:holee-AD}
\psi_{i+1, k}
\; = \; \tfrac{1}{2}\, e^{-r_{i, k-1} \Delta t}\, \psi_{i, k-1}
\,+\, \tfrac{1}{2}\, e^{-r_{i, k} \Delta t}\, \psi_{i, k},
\qquad \psi_{0, 0} = 1,
\end{equation}
with the convention $\psi_{i, -1} = \psi_{i, i+1} = 0$. The
calibration condition of~\eqref{eq:BDT-fit} is
\begin{equation}
\label{eq:holee-fit}
\sum_{k = 0}^{i+1} \psi_{i+1, k}
\; = \; P(0, t_{i+1}),
\qquad i = 0, 1, \ldots, N-1.
\end{equation}
At step $i$, the scalar $a_i$ enters~\eqref{eq:holee-AD} through the
short rates $r_{i, \cdot}$ on slice $i$, and~\eqref{eq:holee-fit}
becomes one scalar equation in the scalar unknown $a_i$, solved
sequentially outward from $i = 0$.

Under the Gaussian additive specification, the calibration equation
is monotone in $a_i$ and admits a unique solution at every step,
without the lognormal pathologies that affect BDT and lognormal HJM
(cf.~\S\ref{sec:BDT-caveats}). This is the reason Ho--Lee is used
here as the sanity check: it is the tractable Gaussian corner of
Table~\ref{tab:master} where the rates-side discrete-to-continuous
statement can be checked against a closed-form target.

\subsection{Convergence check on a synthetic curve}
\label{sec:holee-convergence}

The rates-side convergence statement --- the Ho--Lee analogue of the
bottom arrow of Figure~\ref{fig:square}, which for BDT itself is only
a formal correspondence --- is the statement
\begin{equation}
\label{eq:holee-convergence}
a_i
\; \xrightarrow[\Delta t \to 0]{}
\; f(0, t_i) + \tfrac{1}{2} \sigma^2 t_i^2,
\qquad \text{uniformly in } i \text{ on } [0, T_{\max}],
\end{equation}
matching the continuous mean~\eqref{eq:holee-mean} pointwise. This
convergence is expected as a specialisation of the Nelson--Ramaswamy
framework~\cite{nelson-ramaswamy}; in the Ho--Lee case it should
follow from an expansion of~\eqref{eq:holee-fit} in $\Delta t$,
reading off the leading-order coefficient. We do not carry out that
expansion here, so the paper does not contain a complete proof
of~\eqref{eq:holee-convergence}.

\begin{figure}[htbp]
\centering
\includegraphics[width=0.9\textwidth]{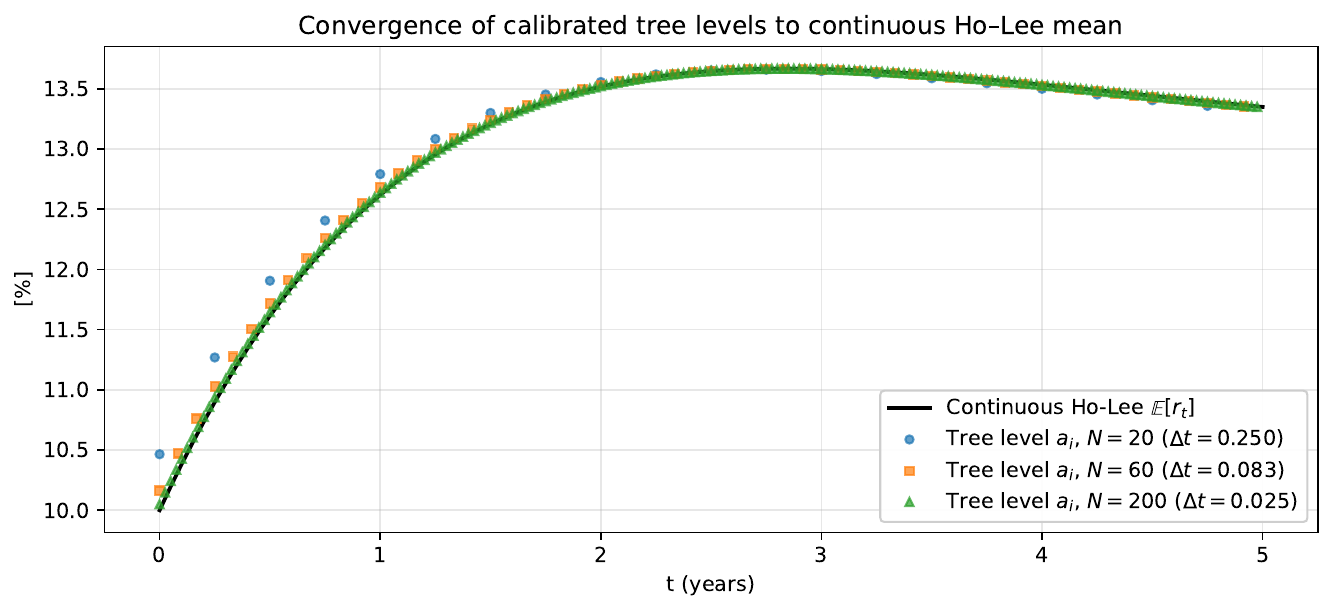}
\caption{Calibrated Ho--Lee tree levels $\{a_i\}$ at three grid
resolutions $N \in \{20, 60, 200\}$, compared to the continuous
target $\E^\Q[r_t] = f(0, t) + \tfrac{1}{2}\sigma^2 t^2$ (black
line). At each resolution, the tree reproduces the initial bond
curve $\{P(0, t_i)\}$ to machine precision (verified in the
accompanying notebook), and the levels converge to the continuous
target as $\Delta t \to 0$.}
\label{fig:holee-convergence}
\end{figure}

We instead verify~\eqref{eq:holee-convergence} numerically, against
its closed-form continuous limit. Take a
smooth synthetic initial forward curve of the Nelson--Siegel type,
\begin{equation}
\label{eq:NS-curve}
f(0, T) = \beta_0 + \beta_1\, e^{-\lambda T} + \beta_2\, \lambda T\, e^{-\lambda T},
\end{equation}
with $\beta_0 = 12\%$, $\beta_1 = -2\%$, $\beta_2 = 6\%$, and
$\lambda = 0.5\text{ yr}^{-1}$, chosen to resemble a mildly humped
BRL-DI curve. Take $\sigma = 1.5\%$ (150 bps of instantaneous
forward-rate vol) and horizon $T_{\max} = 5$ years. Calibrate the
additive tree at three grid resolutions $N \in \{20, 60, 200\}$ (so
$\Delta t \in \{0.25, 0.083, 0.025\}$ years) by forward induction
on~\eqref{eq:holee-fit}, solved for $a_i$ at each step by scalar root
finding. Figure~\ref{fig:holee-convergence} plots the calibrated
$\{a_i\}$ against the continuous target~\eqref{eq:holee-mean}.

\begin{figure}[htbp]
\centering
\includegraphics[width=0.7\textwidth]{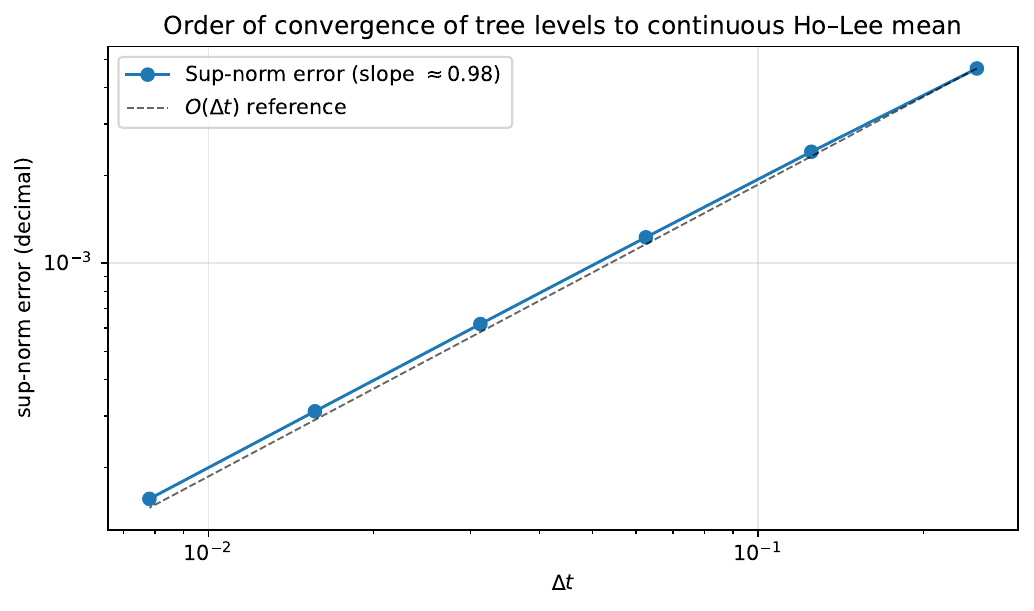}
\caption{Sup-norm error between calibrated tree levels $\{a_i\}$ and
continuous target $\E^\Q[r_t]$, at grid resolutions
$N \in \{20, 40, 80, 160, 320, 640\}$, on log--log axes. The fitted
slope is $0.98$ (dashed reference line has slope exactly $1$), i.e.\
an observed $O(\Delta t)$ rate for the additive recombining tree.
Errors are in decimal units ($10^{-3} = 10$~bps), whereas
Table~\ref{tab:convergence} reports them in percent.}
\label{fig:holee-order}
\end{figure}

The visual convergence in Figure~\ref{fig:holee-convergence} is
quantified by the sup-norm error between $\{a_i\}$ and
the continuous target at matching grid points, plotted against
$\Delta t$ in Figure~\ref{fig:holee-order} on log--log axes. The
fitted slope is very close to $1$, i.e.\ an observed first-order
rate. The Nelson--Ramaswamy framework guarantees convergence but not
its order; the rate reported here is an empirical finding.

The Ho--Lee check makes concrete the two structural claims from
Sections~\ref{sec:HJM}--\ref{sec:parallel}: that the HJM drift
condition, specialised to a specific vol structure, produces an
explicit drift $\theta^*(t)$ enslaved by the initial curve; and
that forward induction on Arrow--Debreu prices reproduces, in the
limit, the short-rate mean~\eqref{eq:holee-mean} implied by that
drift. The BDT lognormal case, more relevant in practice but subject
to the lognormal caveats of~\S\ref{sec:BDT-caveats}, does not admit
an equally clean verification: its continuous limit is problematic.
The Gaussian Ho--Lee choice avoids this and lets the Ho--Lee analogue
of the bottom arrow of Figure~\ref{fig:square} be checked against a
closed-form target, free of the lognormal caveats --- numerically,
not by proof.

\subsection{An empirical curve: 30-June-2025 BRL~DI}
\label{sec:holee-empirical}

The verification of \S\ref{sec:holee-convergence} was carried out on
a smooth synthetic curve, chosen to keep the exercise controlled and
reproducible without external data dependencies. To show that the
verification is not an artefact of the synthetic choice we repeat it
here on a real market curve: the 30-June-2025 settlement curve of the
Brazilian one-day interbank deposit futures (DI1), an emerging-market
interbank money-market curve whose daily settlement rates are
published by B3 S.A.\ -- Brasil, Bolsa, Balc\~ao. B3 settled
$n = 39$ DI1 contracts on that date, spanning maturities from one
business day out to approximately $14.4$ years. DI1 settlement rates
are quoted as annual exponential rates on a 252-business-day basis;
we convert each to a continuously compounded zero rate
$z = \ln(1 + r^{\mathrm{DI}})$ on a business-day/252 time axis.
We fit a standard
four-parameter Nelson--Siegel curve to the resulting zero rates and
obtain $\beta_0 = 12.08\%$, $\beta_1 = 1.64\%$, $\beta_2 = 3.56\%$,
$\lambda = 3.30\,\text{yr}^{-1}$, with sup-norm fit residual of
$30$~bps and RMSE of $17$~bps. The residual reflects a known
limitation of the four-parameter family on flat-then-descending
curves; a Svensson (6-parameter) fit reduces the sup-norm by only about
$1.5$~bps on this date, so we adopt NS-4 and report the
$30$-bps residual honestly. The fit yields smooth closed-form
expressions for $f(0, T)$, $\partial_T f(0, T)$, and $P(0, T)$,
which we feed unchanged into the calibration routine of
\S\ref{sec:holee-convergence} with $\sigma = 2\%$; horizon
$T_{\max} = 14.4$ years matches the longest observed vertex.

\begin{figure}[htbp]
\centering
\includegraphics[width=0.85\textwidth]{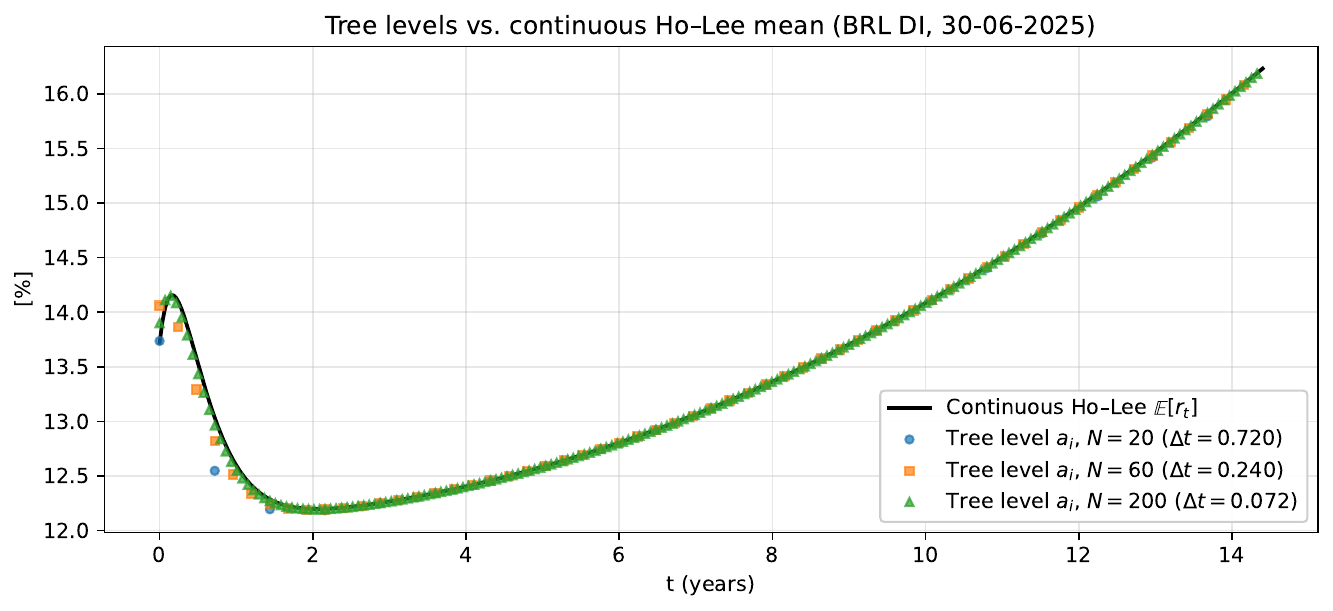}
\caption{Calibrated Ho--Lee tree levels $\{a_i\}$ on the 30-June-2025
BRL~DI curve, at three grid resolutions $N \in \{20, 60, 200\}$,
compared to the continuous target $\E^\Q[r_t] = f(0, t) +
\tfrac{1}{2}\sigma^2 t^2$ obtained from the Nelson--Siegel-fitted
forward curve. Bond reproduction against the fitted curve is exact
to $\sim 10^{-16}$ at every tree slice. The upward trajectory at the
long end is dominated by the Ho--Lee convexity term
$\tfrac{1}{2}\sigma^2 t^2 \approx 4.15\%$ at $t = 14.4$ yr, not by
curve information.}
\label{fig:holee-di-convergence}
\end{figure}

The convergence-order analysis on this curve, on a ladder extended
up to $N = 3200$, gives a fitted log--log slope of $0.95$ on the
fine part ($N \geq 320$), consistent with an $O(\Delta t)$ rate.
Coarse resolutions with
$\Delta t \gtrsim 0.2$~yr are pre-asymptotic, since the fitted decay
$\lambda \approx 3.3$ implies a characteristic short-end scale
$1/\lambda \approx 0.3$~yr; the full-ladder slope drops to $0.72$
because the coarse resolutions have not yet reached the asymptotic
regime. Table~\ref{tab:convergence} reports the full ladder and the
fitted slopes for the BRL DI curve and, for sensitivity, for two
qualitatively different synthetic curves: a flat low-rate curve
($\beta_1 = \beta_2 = 0$) and an inverted--humped curve
($\beta_1 = 5\%$, $\beta_2 = -6\%$, $\lambda = 1.5\,\text{yr}^{-1}$,
i.e.\ short-end scale $1/\lambda \approx 0.67$~yr). The errors do not
depend on the level $\beta_0$, since a constant shift of $f(0, \cdot)$
shifts $a_i$ and $\E^\Q[r_{t_i}]$ alike. The fine-grid slope is
consistently close to one across all three curve shapes; the
full-ladder slope reflects how well the coarse grids resolve each
curve's short end.

\begin{table}[htbp]
\centering
\caption{Sup-norm error $\max_i |a_i - \E^\Q[r_{t_i}]|$ (in \%) at
each grid resolution $N$, for three initial forward curves, with
$\sigma = 2\%$ and horizon $T_{\max} = 14.4$~yr. The last two
columns are the fitted log--log slopes across all resolutions and
across the fine part ($N \geq 320$). Entries are rounded to three
decimals; entries shown as $0.000$ are below $5 \times 10^{-4}\%$, and
slopes are fitted on unrounded values.}
\label{tab:convergence}
\small
\begin{tabular}{lccccccccrr}
\toprule
Curve & $N{=}20$ & $40$ & $80$ & $160$ & $320$ & $640$ & $1600$ & $3200$
      & slope$_{\text{all}}$ & slope$_{\text{fine}}$ \\
\midrule
BRL DI (fitted)     & 0.484 & 0.437 & 0.317 & 0.215 & 0.124 & 0.067 & 0.028 & 0.014 & 0.72 & 0.95 \\
Flat low-rate       & 0.033 & 0.019 & 0.010 & 0.005 & 0.003 & 0.001 & 0.001 & 0.000 & 0.96 & 0.99 \\
Inverted / humped   & 3.574 & 2.276 & 1.296 & 0.693 & 0.359 & 0.182 & 0.074 & 0.037 & 0.92 & 0.99 \\
\bottomrule
\end{tabular}
\end{table}

Two observations follow. First, the fine-grid slope is close to
one across all three curves --- first-order convergence is
empirically robust to the shape of the initial curve,
provided the grid is fine enough to resolve its features. Second,
the absolute magnitude of the sup-norm error depends strongly on
the curve shape: the humped curve has errors about two orders of
magnitude larger than the flat curve at every resolution, because its short-end
gradient is larger and the finite-difference approximation of
$\partial_T f(0, t)$ implicit in the tree calibration is more
strained. In every case a fine tree ($N \geq 1600$) brings the
error down to a few basis points or less, still decreasing at first
order. The sensitivity study also
indicates, incidentally, that the fine-grid slope does not depend
on the vol level $\sigma$: repeating the exercise with
$\sigma \in \{1\%, 2\%, 3\%\}$ reproduces the BRL DI row of
Table~\ref{tab:convergence} numerically. On this curve the error is
dominated by the short-end gradient of the initial curve, which does
not involve $\sigma$. The vol level enters the error only through the
discretisation of the convexity term $\tfrac{1}{2}\sigma^2 t^2$,
which is negligible on the BRL DI curve but becomes the main
contribution on the flat curve, whose short-end gradient is small;
there the error does depend on $\sigma$.

\begin{figure}[htbp]
\centering
\includegraphics[width=0.9\textwidth]{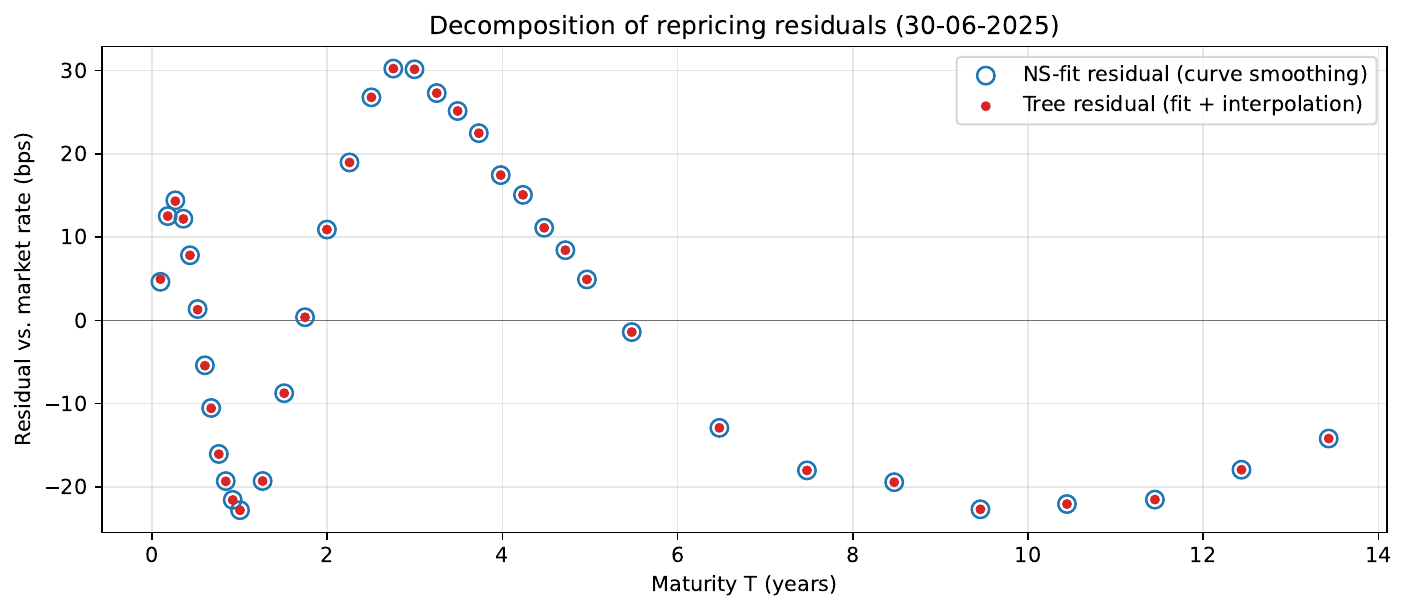}
\caption{Decomposition of repricing residuals on the 30-June-2025
BRL~DI curve. Open blue circles: NS-fit residual (zero rate implied
by the fitted curve minus observed zero rate, in basis points). Filled
red dots: tree residual (zero rate implied by the fine tree minus
observed zero rate). The
two overlap to within $0.32$~bps sup-norm --- the tree reproduces
the \emph{fitted} curve to well below one basis point. Reproduction
of the \emph{market} curve is limited by the NS-4 fit ($\sim 30$~bps
sup-norm), not by the tree.}
\label{fig:holee-di-residuals}
\end{figure}

The empirical check that most directly closes the
calibration--pricing loop is the following. At every market
maturity $T_k \in [0, T_{\max}]$,
evaluate the tree bond price by log-linear interpolation of $\sum_j
\psi_{i,j}$ across the fine ($N = 400$) tree grid, and compare with
the market-observed $P^{\text{mkt}}(0, T_k)$. The tree, by construction,
reproduces the \emph{fitted} bond curve at every grid point to machine
precision; what we measure at market maturities is the sum of two
effects: the NS-fit residual at those maturities and the
interpolation error between grid points. Figure~\ref{fig:holee-di-residuals}
displays both.

Quantitatively, sup-norm NS-fit residual is $30$~bps; sup-norm tree
residual is $30$~bps; their difference --- the interpolation
error between grid points --- has sup-norm $0.32$~bps and RMSE
$0.06$~bps. Over the tested grids, the calibrated tree
satisfies the bond-reproduction conditions and remains locally
arbitrage-free: transition probabilities are $p_{i,j} = 1/2 \in (0,1)$
and the Arrow--Debreu weights satisfy $\psi_{i,j} > 0$ at every node, to
machine precision. No material grid artefacts were detected; the
tree's repricing quality against the market, in the setups examined,
is limited by the curve-fitting step upstream rather than by the
tree itself. This
is the empirical realisation of the discrete no-arbitrage condition
$P(0, t_{i+1}) = \sum_j \psi_{i+1, j}$ of
Section~\ref{sec:BDT-discrete-HJM}: the algorithm enforces bond
reproduction \emph{against the fitted curve} exactly at grid points,
and log-linear interpolation of discount factors between grid points
is the only additional source of error, at the sub-basis-point level
reported above. A general absence-of-arbitrage guarantee for arbitrary
market surfaces and grids is outside the scope of this
verification.

\medskip
\noindent\textbf{Scope of the verification.} What we have exhibited
in \S\S\ref{sec:holee-convergence}--\ref{sec:holee-empirical} is the
Ho--Lee analogue of the bottom (rates-side) horizontal arrow of
Figure~\ref{fig:square}, checked numerically. The analogous horizontal arrow on the equity side ---
Derman--Kani $\to$ Dupire under a tractable local-vol specification
--- admits an analogous numerical check, which we do not develop
here. The verification is partial in an
important sense: one horizontal arrow, not both; and the two
vertical arrows of Figure~\ref{fig:square} are structural analogies
(\S\ref{sec:scope}) and not the subject of a numerical check.

A pair of companion notebooks implementing all calculations of this
section --- the synthetic curve of \S\ref{sec:holee-convergence} and
the empirical DI curve of \S\ref{sec:holee-empirical}, including
Figures~\ref{fig:holee-di-convergence} and~\ref{fig:holee-di-residuals}
--- is provided as supplementary material and is archived on
Zenodo~\cite{code-zenodo}, together with the data snapshot and a
script reproducing Table~\ref{tab:convergence}. Both notebooks are deliberately
self-contained: the synthetic one has no external dependencies, and
the empirical one reads an archived snapshot of B3's public DI1
settlement data, included with the code. Either can be adapted to a different reference
date, vol level, or horizon by editing the parameters at the top of
the notebook.

\section{Discussion and Limitations}
\label{sec:limitations}

The parallel developed in the previous sections is a synthesis, not
a theorem; it deserves an explicit statement of what it does and
does not claim. This section catalogues the main limitations, both
of the individual constructions and of the parallel itself, and
flags directions in which the framework extends to adjacent markets.

\subsection{Limitations of the individual constructions}
\label{sec:limitations-individual}

\emph{Dupire and local vol.} The inversion~\eqref{eq:dupire-inversion}
requires $\partial_{KK} C > 0$, routinely violated on interpolated
market surfaces (``negative local variance''); arbitrage-free
interpolation~\cite{gatheral-book, kahale} addresses this. The
Hagan--Kumar--Lesniewski--Woodward critique~\cite{hagan-managing}
shows that local-vol dynamics of implied volatility does not match
realised dynamics, motivating stochastic-vol or mixed overlays;
this does not affect the Dupire construction but qualifies its use
for vega and vanna hedging.

\emph{Derman--Kani.} The tree fits market calls exactly at every
node, propagating input noise through the forward-induction
cascade; regularised variants~\cite{barle-cakici, rubinstein-impliedtree}
trade exact reproduction for robustness. Extension to trinomial
trees~\cite{derman-kani-chriss} adds flexibility.

\emph{HJM.} The general framework does not automatically produce a
Markovian short rate; only vol structures of separable or
exponentially-decaying form do (cf.~\cite{cheyette-1992,
ritchken-sankarasubramanian, bjork-book}). Multi-factor extension is algebraically routine
($\alpha(t, T) = \sum_k \sigma^{(k)}(t, T) \Sigma^{(k)}(t, T)$) but
complicates calibration.

\emph{BDT.} Two caveats compound on the horizontal arrow
BDT $\leftrightarrow$ HJM lognormal in Figure~\ref{fig:square}. First,
lognormal specifications are pathological in continuous time
(\S\ref{sec:BDT-caveats}): the BDT continuous limit~\eqref{eq:BDT-SDE}
has $\E^\Q[B_t] = \infty$ for every
$t > 0$~\cite{hogan-weintraub, sandmann-sondermann}, and the lognormal
HJM specification~\eqref{eq:HJM-lognormal} has forward rates that
explode in finite time with positive
probability~\cite{morton-1988, HJM-1992}. Second, and more
fundamental for the correspondence, even setting these pathologies aside,
HJM~\eqref{eq:HJM-lognormal} does not produce a Markov short rate
via It\^o (\S\ref{sec:BDT-HJM-map}): the drift $\partial_T f(t,t)$
depends on the full forward curve, so the tree-derived
SDE~\eqref{eq:BDT-SDE} is a specific Markov approximation to the
non-Markov short rate implicit in HJM, not a direct It\^o
consequence. In the discrete tree these subtleties are masked by
the finiteness of the state space and by direct calibration. The
Gaussian Ho--Lee sanity check (\S\ref{sec:holee}) is free of both
defects, and there the rates-side convergence statement is checked
numerically against a closed-form continuous limit.

\subsection{What the parallel does not capture}
\label{sec:limitations-parallel}

Three features of realistic derivative markets fall outside the
scope of the parallel and deserve mention. \emph{Instantaneous
correlation and multiple factors} require extra columns in
Table~\ref{tab:master} but do not alter the spine. \emph{Jumps}
replace Fokker--Planck by a partial integro-differential equation
and modify the forward equations by a compensator term; the
Bentata--Cont treatment~\cite{bentata-cont} extends Dupire's
manipulation to general semimartingales. \emph{Path-dependence}
(volatility clustering, hysteresis in rates) is a structural
limitation of the marginal-inverse-problem approach the parallel
unifies, not specific to any of the four constructions; handling it
calls for tools designed for path-dependent functionals, such as the
functional It\^o calculus~\cite{cont-fournie}.

\subsection{Status of the vertical bridges}
\label{sec:limitations-vertical}

Section~\ref{sec:scope} inventoried the three kinds of relations in
Figure~\ref{fig:square}: a continuous-limit relation (top arrow,
equity side), a formal correspondence (bottom arrow, BDT and lognormal
HJM, with the Ho--Lee analogue checked numerically), and structural
analogies (vertical arrows, across markets). We reiterate here only the point
that matters for this section: the cross-market vertical analogies,
at our finite-dimensional level of treatment, are not theorems and
could be given rigorous status only in an infinite-dimensional
framework of the type developed
in~\cite{carmona-nadtochiy-2009, schweizer-wissel} ---
which does not itself establish the specific correspondences drawn
here. This is the one
respect in which the paper is most vulnerable to overclaim; we
frame the parallel throughout as a common spine plus analogous
technical devices, not as a single theorem.

\subsection{Extensions the parallel suggests}
\label{sec:limitations-extensions}

The paper's five-stage spine, applied to other two-parameter market
observables, suggests analogous unifications --- each of which is a
template specialisation rather than a corollary of the parallel
established here, and each requires verification of its target
market's specific technical conditions. \emph{Credit spreads}: in
reduced-form modelling, the default intensity $\lambda(t, T)$ can
play a role analogous to $f(t, T)$ and defaultable zeros a role
analogous to $P$; a credit-analogue drift condition can be derived
by an argument structurally similar to that of
Section~\ref{sec:HJM}, and a forward-induction tree with discount
factor $r + \lambda$ can calibrate the credit curve. The technical
conditions for this correspondence to be rigorous
(bounded jump intensity, no simultaneous jumps in $\lambda$ and
market data, etc.) require separate verification and are not
established here; see~\cite{brigo-mercurio} (ch.~22) for a detailed
treatment. \emph{Commodity vol surfaces}: the Dupire
manipulation admits an analogue that includes a convenience-yield
term; the technical conditions differ from the equity case and are
outside the scope of this paper. \emph{The LIBOR Market
Model}~\cite{BGM-1997}: HJM formulated in discretely compounded
forward rates admits its own drift condition
(see~\cite{brigo-mercurio}, ch.~6); since the short rate is not Markov
in this setting, its discrete counterpart is a simulation scheme
rather than a recombining short-rate tree. The
value of recognising the parallel is that such extensions become
identifiable rather than surprising, though each requires its own
verification.

\section{Conclusion}
\label{sec:conclusion}

Every option pricing textbook devotes chapters to Dupire, HJM,
Derman--Kani, and BDT. Few draw the arrows between them. In the
classical exposition the four are united only by the abstract notion
of risk-neutral pricing; the concrete family resemblance --- the
common structural argument, the shared spine of reasoning, the
common one-node-per-market-datum calibration pattern in the discrete
versions --- is left implicit. This paper made it explicit.

Two claims summarise the contribution. First, the four constructions
share a common logical spine: fix a $\Q$-martingale encoding an
observable market price; express it as a functional of the postulated
dynamics via a suitable propagator; impose that the discounted
price has drift zero; apply a technical device that turns this
martingality condition into a pointwise or per-node identity; read
off the free coefficient.
Even though the concrete technical devices differ across columns ---
integration by parts against a density, stochastic Fubini,
node-by-node fitting to market prices, forward induction on
Arrow--Debreu prices --- the spine is common. Second, the
discrete-to-continuous relation is a genuine convergence result on the
equity side, where the target dynamics are Markov (Nelson--Ramaswamy);
on the rates side it is supported numerically in the Markov Ho--Lee
case of Section~\ref{sec:holee}, while the BDT/lognormal-HJM relation is
retained as a formal correspondence; across markets, the analogy is
structural at our level of treatment and a rigorous formulation would naturally be sought in an
infinite-dimensional HJM-type framework such as that of Carmona and
Nadtochiy, which does not itself establish the correspondence
proposed here. We
distinguished these three levels carefully to avoid overclaiming, and were
explicit in Section~\ref{sec:BDT-HJM-map} about the sense in which
the BDT $\leftrightarrow$ HJM lognormal correspondence is formal rather than a
rigorous It\^o consequence.

The value of recognising the parallel is that adjacent markets stop
looking like unrelated re-derivations. Reduced-form credit models
admit a three-move argument analogous to HJM's with default
intensities in place of forward rates; commodity vol surfaces admit
an analogous Dupire-type inversion once a convenience-yield
correction is included; forward LIBOR rates specialise HJM under a
discrete-tenor structure. Each of these extensions is a
\emph{template specialisation}, not a corollary --- each requires
verification of its target market's specific technical conditions,
which are outside the scope of this paper. What the parallel offers
is not universal identity but a common structural template that
saves the reader from re-deriving the machinery in each new context.
Rather than four disconnected recipes, one has a template that
specialises. This is what the parallel buys.

\appendix

\section{Proof of Lemma~\ref{lem:key} (It\^o--adjoint duality)}
\label{app:lemma}

Let $X = (X_t)$ be the It\^o diffusion
$dX_t = \mu(X_t, t) \dt + \sigma(X_t, t) \dW$
with transition density $q(y, t)$, and let $\varphi \in C^2(\R)$ have
polynomial growth. Assume that $q$ is $C^{2,1}$ and that $q$,
$\partial_y q$ and $\partial_t q$ decay faster than any polynomial as
$|y| \to \infty$.

\emph{First equality.} Writing
$\E^\Q[\varphi(X_t)] = \int \varphi(y)\, q(y, t) \dy$ and
differentiating under the integral sign, justified by the decay of
$\partial_t q$, gives $\frac{d}{dt}\E^\Q[\varphi(X_t)] = \int \varphi\,
\partial_t q \dy$.

\emph{Second equality.} This is the Kolmogorov forward equation
$\partial_t q = \Ladj q$.

\emph{Third equality.} Integration by parts, once for the drift term
and twice for the diffusion term, transfers the differential action
from $\Ladj$ to $\LL$; the boundary terms vanish because $q$ and
$\partial_y q$ decay faster than the polynomial growth of $\varphi$
and $\varphi'$:
\begin{equation*}
\int \varphi(y)\, \Ladj q(y, t) \dy
= \int (\LL \varphi)(y, t)\, q(y, t) \dy.
\end{equation*}

\emph{Fourth equality.} This is the definition of the expectation of
$(\LL \varphi)(X_t, t)$ against the density $q$.

\emph{Consistency with It\^o's formula.} Applying It\^o's formula,
\begin{equation*}
d \varphi(X_t) = (\LL \varphi)(X_t, t)\dt
+ \varphi'(X_t) \sigma(X_t, t) \dW,
\end{equation*}
and, under polynomial growth of $\varphi$ and Lipschitz regularity of
$\mu, \sigma$, the stochastic integral is a $\Q$-martingale; taking
expectations recovers the outer identity
$\frac{d}{dt} \E^\Q[\varphi(X_t)] = \E^\Q[\LL \varphi(X_t, t)]$
directly. A complete proof under precise regularity is in
\cite{karatzas-shreve, oksendal-book}.

\section{Explicit integration by parts in the Dupire derivation}
\label{app:dupire-ibp}

Differentiating~\eqref{eq:C-def} in $T$ and
substituting~\eqref{eq:FP-loc},
\begin{equation}
\label{eq:app-dTC}
e^{rT}(\partial_T C + rC)
= -\int_K^{+\infty} (S - K)\, \partial_S[r S q] \dS
+ \tfrac{1}{2} \int_K^{+\infty} (S - K)\, \partial_{SS}[\sigma_\loc^2 S^2 q] \dS.
\end{equation}
Denote the two integrals $J_1$ and $J_2$.

\medskip
\noindent\emph{First integral $J_1$ (one IBP).} With $u = S - K$,
$dv = \partial_S[r S q] \dS$:
\begin{align*}
J_1 &= -\Bigl[(S - K)\, r S q\Bigr]_{S = K}^{S \to \infty}
+ \int_K^{+\infty} r S q \dS.
\end{align*}
The boundary term at $S = K$ vanishes ($S - K = 0$); the boundary
term at $S \to \infty$ vanishes provided $S^2 q(S, T) \to 0$. This
tail-decay condition is \emph{assumed} (hypothesis (iii) of
Theorem~\ref{thm:dupire}); it does not follow automatically from
boundedness of $\sigma_\loc$, and must be assumed or verified for the
model at hand. Splitting $S = (S - K) + K$
and using \eqref{eq:C-def} and~\eqref{eq:BL2}:
\begin{equation*}
J_1 = r e^{rT} C - r K e^{rT} \partial_K C.
\end{equation*}

\medskip
\noindent\emph{Second integral $J_2$ (two IBPs).} With
$\Phi(S, T) := \sigma_\loc^2(S, T) S^2 q(S, T)$: first IBP with
$u = S - K$, $dv = \partial_{SS} \Phi \dS$ gives
$2 J_2 = [(S - K) \partial_S \Phi]_K^{\infty} - \int_K^{+\infty}
\partial_S \Phi \dS$. Both boundary terms vanish: the first because $S - K = 0$, the second
under the assumed decay $\partial_S \Phi = o(1/S)$ and $\Phi \to 0$
as $S \to \infty$ (again part of hypothesis (iii), not a consequence
of bounded $\sigma_\loc$). The remaining
integral is elementary: $-\int_K^{+\infty} \partial_S \Phi \dS =
\Phi(K, T) = \sigma_\loc^2(K, T) K^2 q(K, T)$. Using~\eqref{eq:BL2},
\begin{equation*}
J_2 = \tfrac{1}{2} \sigma_\loc^2(K, T) K^2 e^{rT} \partial_{KK} C.
\end{equation*}

\medskip
\noindent\emph{Assembly.} Substituting $J_1$ and $J_2$
into~\eqref{eq:app-dTC}, cancelling $r C e^{rT}$ and dividing
by $e^{rT}$ yields Dupire's equation~\eqref{eq:dupire-PDE}.

\section{Notation}
\label{app:notation}

\small
\begin{tabular}{@{}l@{\quad}l@{}}
\toprule
\multicolumn{2}{@{}l@{}}{\textit{Probability and calculus}} \\
$\Q$              & risk-neutral measure \\
$W_t$             & standard $\Q$-Brownian motion \\
$B_t$             & bank-account num\'eraire, \eqref{eq:bank} \\
$\E^\Q$, $\E^\Q_t$ & expectation, conditional expectation under $\Q$ \\
$\LL$, $\Ladj$    & generator and $L^2$-adjoint, \eqref{eq:generator}--\eqref{eq:adjoint} \\
$q(y, t)$         & transition density \\
\midrule
\multicolumn{2}{@{}l@{}}{\textit{Equity market}} \\
$S_t$             & spot price, \eqref{eq:S-dyn} \\
$r$               & (deterministic) short rate \\
$\sigma_\loc(S, t)$ & local volatility \\
$C(K, T)$         & European call price at time $0$, \eqref{eq:C-def} \\
$C_t(K, T)$       & time-$t$ call price, Table~\ref{tab:dupire-HJM} \\
$K, T$            & strike, maturity \\
\midrule
\multicolumn{2}{@{}l@{}}{\textit{Rates market}} \\
$r_t$             & (stochastic) short rate \\
$P(t, T)$         & zero-coupon bond price, \eqref{eq:P-def} \\
$f(t, T)$         & instantaneous forward rate, \eqref{eq:f-def} \\
$\alpha(t, T)$    & drift of $df(t, T)$ \\
$\sigma(t, T)$    & vol of $df(t, T)$ \\
$A(t, T)$         & $= \int_t^T \alpha(t, u) \du$, \eqref{eq:integrated} \\
$\Sigma(t, T)$    & $= \int_t^T \sigma(t, u) \du$, \eqref{eq:integrated} \\
$\theta^*(t)$     & Ho--Lee short-rate drift, \eqref{eq:holee-SDE} \\
\midrule
\multicolumn{2}{@{}l@{}}{\textit{Discrete grids and trees}} \\
$\Delta t$, $t_i$, $N$ & time step, grid points, number of steps \\
$(i, j)$          & tree node: time index $i$, up-count $j$ \\
$p_{i, j}$        & up-transition $\Q$-probability \\
$d_{i, j}$        & one-step discount factor \\
$\psi_{i, j}$     & Arrow--Debreu price of node $(i, j)$, \eqref{eq:AD-recursion} \\
$S_{i, j}$, $r_{i, j}$ & spot / short-rate value at node $(i, j)$ \\
$F_{i, j}$        & one-step forward $e^{r\Delta t} S_{i,j}$, \eqref{eq:DK-noarb} \\
$C_{i, j}(K)$     & value at node $(i, j)$ of the call struck at $K$ \\
$U_i$, $\sigma_i$ & BDT median and volatility parameters at $t_i$ \\
$a_i$             & Ho--Lee tree level at $t_i$, \eqref{eq:holee-tree-r} \\
\bottomrule
\end{tabular}

\end{document}